\documentclass[pdflatex,sn-mathphys-ay]{sn-jnl}

\usepackage{graphicx}%
\usepackage{multirow}%
\usepackage{amsmath,amssymb,amsfonts}%
\usepackage{amsthm}%
\usepackage{mathrsfs}%
\usepackage[title]{appendix}%
\usepackage{xcolor}%
\usepackage{textcomp}%
\usepackage{manyfoot}%
\usepackage{booktabs}%
\usepackage{algorithm}%
\usepackage{algorithmicx}%
\usepackage{algpseudocode}%
\usepackage{listings}%

\usepackage{cancel}
\usepackage{ulem}
\usepackage{subcaption}
\usepackage{tikz}
\usetikzlibrary{arrows.meta,angles,quotes}

\newcommand*{\rouge}[1]{\textcolor{black}{#1}}

\theoremstyle{thmstyleone}%
\theoremstyle{thmstyletwo}%

\theoremstyle{thmstylethree}%

\begin{document}

\title[Article Title]{Modulational instabilities of short-crested waves due to crossing seas in deep water }


\author*[1]{\fnm{Malek} \sur{Abid}}\email{malek.abid@univ-amu.fr}

\author[1]{\fnm{Christian} \sur{Kharif}}\email{christian.kharif@centrale-med.fr}

\equalcont{These authors contributed equally to this work.}

\author[2]{\fnm{Marc} \sur{Francius}}\email{francius.marc@univ-tln.fr}

\equalcont{These authors contributed equally to this work.}

\affil[1]{\orgdiv{Aix-Marseille Universit\'e}, \orgname{CNRS, Centrale Marseille}, \orgaddress{\street{IRPHE}, \city{UMR 7342}, \postcode{13384}, \state{Marseille}, \country{France}}}

\affil[2]{\orgdiv{Universit\'e de Toulon}, \orgname{CNRS/INSU}, \orgaddress{\street{IRD, MIO}, \city{UMR 110}, \postcode{83957}, \state{La Garde}, \country{France}}}



\abstract{\textbf{\rouge{We investigate the modulational instability of weakly nonlinear short-crested waves (SCW) in deep water using a system of two coupled nonlinear Schr\"odinger equations (CNLS). SCW are formed by two identical progressive plane-wave trains crossing at an angle $2\theta$, equivalently by reflection from a vertical sea wall with $\theta_w=\pi/2-\theta$. The unstable modes are interpreted using two quartet-resonance classes: class Ia couples the two fundamental components of the SCW to two sidebands, whereas class Ib consists of two degenerate quartet interactions associated separately with each incident wave train. For class Ib, we show that the dynamics of one incident wave is exactly governed by the classical scalar 1+1D NLS equation within the class of CNLS solutions for which the modulus of the second envelope remains spatially uniform and constant in time, its effect being reduced to a removable phase shift; the corresponding scalar-NLS maximal growth rate is independent of angle. Maximal growth rates are compared with results from the Euler and Zakharov equations. Agreement is good in the weak-steepness regime, especially for class Ib, while quantitative discrepancies increase with steepness. For class Ia, the CNLS prediction deteriorates for $\theta_w<55^\circ$ (equivalently $\theta>35^\circ$, i.e. crossing angle $2\theta>70^\circ$), where the reduced model approaches focusing--defocusing transition regimes.}}}




\maketitle
%
%
%
%
%
%
%
%
%
\section {Introduction}
The main motivation of this paper is to investigate the modulational instability of Short-Crested Waves (SCW) in deep water within the framework of a system of two \rouge{coupled nonlinear} Schr\"{o}dinger equations (CNLS). Many studies \rouge{have investigated} the formation of rogue waves \rouge{through} modulational instability mechanisms affecting 3D ocean gravity waves in deep water, within the framework of crossing seas. \rouge{In this context,} these complex sea states, which consist of more than one wave system with different directions of propagation and different dominant frequencies, have received increased attention over the past decades, \rouge{particularly in the context of two-wave systems}. In particular, it is thought that \rouge{modulational} instability and rogue waves may be more prominent in crossing seas, but \rouge{these phenomena are still far from fully understood}. \\
 The \rouge{most widely used} definition of a rogue wave \rouge{is that of} an extreme wave whose \rouge{wave height exceeds} twice the significant wave height or whose \rouge{crest height exceeds} 1.25 times the significant wave height. The most \rouge{famous} rogue wave is the New Year Wave \rouge{(also known as the Draupner wave)} recorded in the North Sea on \rouge{1 January 1995} at the Draupner platform. Interestingly, \rouge{during the Draupner incident, the sea state consisted of two wave systems} (\cite{haver2004a}).  Very recently, \cite{mcallister2019} were able to \rouge{experimentally reproduce the scaled crest height and total wave height of the New Year Wave in a circular wave tank, with two wave systems crossing at a large angle}.\\
Actually, a great variety of mechanisms have been proposed as explanations \rouge{for} the formation of rogue waves, but we will not enter into a detailed discussion of this subject here. The interested reader may refer to \cite{dysthe2008}, \cite{kharif2009} and \cite{onorato2013}. The focus here is therefore not on the direct description of rogue waves as isolated extreme events, but rather on the evolution of modulational instabilities in crossing seas, through which such extreme waves may emerge from weakly nonlinear crossing wave trains.\\
To better understand the formation of these \rouge{extreme} waves \rouge{in} crossing seas, the first step is to investigate the modulational stability of short-crested waves. In this respect, the present study \rouge{provides a unique opportunity to pay tribute to} our colleague Lili Kimmoun, who passed away in 2023. Indeed, her PhD thesis concerned the experimental and analytical study of short-crested waves (SCW) \rouge{at arbitrary water depths}. She published two papers on this topic: \cite{kimmoun1999a} and \cite{kimmoun1999b}. \\
Many authors have \rouge{calculated these surface patterns analytically or numerically}. \rouge{These include} \cite{fuchs1952}, \cite{chappelear1961}, \cite{hsu1979}, \cite{ioualalen1993}, \cite{roberts1983}, \cite{roberts_schwartz1983}, \cite{ioualalen2006}. \cite{marchant_roberts1987} investigated the properties of SCW in water of finite depth. \cite{bryant1985} computed  doubly periodic progressive permanent waves in deep water  which are periodic in two orthogonal directions and are steady relative to a frame of reference moving in one of these directions.  These doubly periodic waves are nonlinear \rouge{at leading order}, whereas SCW considered herein are linear \rouge{at leading order}.\\
Numerous studies have been devoted to the stability of SCW in deep water. \rouge{Most concern modulational instability}. Historically, \cite{roskes1976} first presented an analysis of the interaction of two weakly nonlinear crossing wave trains with identical frequencies, using a system of two coupled nonlinear Schr\"{o}dinger equations to describe modulations in a direction along which group velocity projections overlap. He found that when the angle between the directions of propagation of the two modes, $2\theta$, satisfies $0<2\theta <70^{\circ}$ and $136.1^{\circ}<2\theta<180^{\circ}$, sideband instability occurs. This result was confirmed by \cite{onorato2006}, who derived a CNLS system for two modes with identical frequencies \rouge{from the Zakharov equation for deep-water waves}. Given a single weakly nonlinear plane wave, they also showed that the presence of a second weakly nonlinear plane wave travelling in a different direction may \rouge{increase the instability growth rate}. {However, it should be emphasized that the authors compare the growth rates of instability of two different waves: a plane wave and an SCW whose amplitude is twice that of the plane wave. In fact, \cite{ioualalen_kharif1994} showed that, at equal amplitude, SCW are less unstable than plane waves.  Note that \cite{roskes1976} and \cite{onorato2006} \rouge{did not consider oblique perturbations}.
\cite{shukla2006} extended the analysis of \cite{onorato2006} by considering oblique modulational perturbations, while
 \cite{dhar_das1991} derived a system of coupled fourth-order nonlinear Schr\"{o}dinger equations (CMNLS) for two crossing Stokes wave trains and  investigated their modulational stability\rouge{, assuming} that variations take place only in the direction in which group velocity projections overlap. 
  Note that \cite{dhar_das1991} \rouge{also did not consider} oblique modulational instabilities of SCW. {\cite{ablowitz2015} investigated \rouge{rogue-wave generation} within the framework of the CNLS equations due to the interaction of two wave trains travelling in oblique directions in infinite depth. They introduced the concept of the rogue wave condition, which links the angle of interaction with the group velocities of the wave trains.}
Later on, starting from the Zakharov equation in deep water\rouge{,} \cite{gramstad_trulsen2011} derived modified CNLS equations (CMNLS system) to describe the interaction of two weakly nonlinear crossing wave trains with different wavenumbers and investigated their stability to general harmonic perturbations for different values of the fundamental \rouge{wavenumber ratio}. In all cases, the authors considered two wave trains \rouge{with equal wave steepness}. Note that approaches based on the CNLS and Zakharov equations consider weakly nonlinear water waves.\\ 
Using the exact \rouge{potential-flow} Euler equations for water waves, \cite{ioualalen_kharif1994} \rouge{performed an exact linear stability analysis of} of fully nonlinear SCW in deep water and showed that \rouge{at moderate wave steepness,} the dominant resonances are sideband-type instabilities in the direction of propagation of the SCW \rouge{and, depending on $\theta$, also in oblique directions}. The two \rouge{instability classes I and II} defined by \cite{mclean_etal1981} and \cite{mclean1982} \rouge{were divided into four subclasses} Ia, Ib, IIa and IIb. Class Ia corresponds to dominant modulational instability in the direction of propagation of the SCW, whereas class Ib corresponds to dominant modulational instability in the directions of the two fundamental modes of the SCW. \cite{ioualalen_kharif_roberts1999} extended the stability study to SCW in finite depth. \cite{badulin1995} developed a stability analysis of class Ia and class Ib based on the \cite{zakharov1968} Hamiltonian formulation for water waves in deep water. They showed the importance of \rouge{interactions between subclasses} in the computation of the growth rate of instability when class Ia and class Ib overlap or are very close to each other. 
\cite{bridges_lainepearson2005} \rouge{used} a multi-symplectic formulation of the nonlinear \rouge{water-wave} equations in two space dimensions \rouge{to investigate theoretically} the modulational instability of SCW (resonant interaction) embedded in the oblique two-wave interaction (non-resonant) and considered both perturbations propagating in the transverse direction (class Ib) and perturbations propagating in the longitudinal direction (class Ia). They showed that the transverse modulational instability is independent of the linear frequency correction for SCW, while \rouge{the} longitudinal modulational instability is influenced by the SCW frequency correction. 
\cite{lainepearson2010} demonstrated theoretically that the \rouge{growth rate of modulational instability arising from oblique non-resonant interactions} between two waves in deep water may be larger than that of SCW (resonant interaction). For example, \rouge{an amplitude mismatch between the two waves} could amplify the modulational instability.\\
\rouge{In addition to} the experimental investigation of \cite{kimmoun1999a}, \cite{hammack2005} conducted a series of experiments on persistent SCW in deep water. The apparent stability of these bi-periodic surface patterns observed in these experiments \rouge{prompted} \cite{segur2005a} to consider the effect of any amount of damping on the evolution of the modulational instability within the framework of the 2+1 NLS equation\rouge{; they showed that} { any} damping stops the growth of the modulational perturbations. Later on, using the CNLS system\rouge{,} \cite{craig2007} extended the stability analysis of \cite{segur2005a} to SCW and found that any amount of dissipation stabilizes the modulational instability. \cite{henderson2010} confirmed experimentally the findings of  \cite{craig2007}. They used the CNLS system with and without dissipation to compare inviscid and dissipative theories and found that their experimental results corroborate Craig's theoretical results for strong dissipation and are inconclusive for weak dissipation. These findings question the existence of rogue waves generated by the modulational instability. Consequently, \cite{segur2005b} concluded that any amount of damping might affect the early development of rogue waves. However, \rouge{these authors did not account for the effect of wind}. \cite{kharif2010} showed that in the presence of wind, water waves \rouge{of a given frequency} in deep water may suffer modulational instability when the friction velocity is larger than a threshold value. Otherwise, dissipation prevents instability from developing over time. 
\\
\rouge{The statistical properties of rogue waves in deep-water crossing seas} have been investigated by several authors. \cite{toffoli2011} presented \rouge{experimental and numerical results on the evolution} of the kurtosis of the surface elevation in crossing sea states and showed that the number of rogue wave occurrences depends on the angle $\theta$. \cite{trulsen2015} employed different nonlinear models, including the CMNLS and High Order Spectral Method (HOSM) models, to study the probability of rogue wave occurrence during the Prestige accident that occurred in crossing sea states in deep water. Later on, \cite{gramstad2018} used the HOSM to investigate the statistical properties of extreme sea waves and rogue waves. They emphasized the \rouge{effect of the crossing angle on kurtosis}. \cite{brennan2018} used the HOSM solver to investigate  nonlinear random crossing wave systems in deep water whose spectra correspond to \rouge{Draupner-like and JONSWAP spectra}. They found that there are no significant third-order effects responsible \rouge{for} the modulational instability. \cite{liu2022} derived a Benjamin-Feir index (CBFI) measuring the ratio of nonlinear and dispersive terms based on the CNLS system for deep water waves and found that this parameter \rouge{can be used to forecast the probability of rogue waves in crossing seas}. \rouge{Using the CNLS system,} \cite{gronlund2009} \rouge{ran} multiple realizations of the nonlinear interaction of two initial crossing envelopes and found a critical angle, \rouge{which corresponds to the transition of the CNLS system from focusing to defocusing} (the coupling coefficient vanishes). In other words, dominant modulational instability shifts from longitudinal instability to transverse instability. \rouge{They did not discuss} the time range of validity of the numerical simulations of the CNLS system. Very recently\rouge{,} \cite{he2025} used a fully nonlinear approach and the CNLS system to \rouge{statistically characterize the lifetimes of rogue waves in deep-water crossing seas}.
\\
Despite its numerous physical limitations, the CNLS model still represents an attractive alternative to investigate \rouge{the early stages of extreme-wave formation} \rouge{due to modulational instability in two crossing wave trains}. In particular, due to its analytical simplicity and computational efficiency, the CNLS model is \rouge{well suited to rapidly forecasting the potential occurrence of rogue waves}. However, previous studies of the stability of SCW by means of the CNLS system have not explicitly characterized the unstable modes in terms of the class Ia and class Ib subharmonic resonances introduced by \cite{ioualalen_kharif1994} in their exact linear stability analysis of fully nonlinear \rouge{deep-water} SCW. Moreover, as far as we are aware, there are only two papers in the literature, \rouge{namely} \cite{fuhrman2006short} and \cite{fuhrman2006numerical}, \rouge{which investigate the nonlinear evolution} of unstable crossing Stokes waves by means of a fully nonlinear numerical Boussinesq-type model. \rouge{In fact,} only \cite{fuhrman2006numerical} presented numerical results of the nonlinear evolution of unstable SCW in deep water. They studied class Ia instabilities for a configuration close to the plane wave limit and class Ib instabilities for a fully three-dimensional SCW. In any case, they observed that the nonlinear evolution of these instabilities leads to an asymmetric evolution and a permanent frequency \rouge{downshifting}.
\\
The remainder of this paper is organized as follows. Section 2 \rouge{presents} the modulational instability classification of SCW into class Ia and class Ib introduced by \cite{ioualalen_kharif1994}. Section 3 \rouge{examines} the linear stability of SCW \rouge{under} modulational perturbations within the framework of class Ia and class Ib instabilities. Maximal growth rates of instability derived from the CNLS system are compared with those of \cite{ioualalen_kharif1994} and 
\cite{badulin1995}, who used the Euler and Zakharov equations, respectively. Numerical simulations of the nonlinear evolution of the most unstable linear perturbations of class Ia and class Ib are presented in \rouge{Section} 4. \rouge{The conclusion is presented in Section 5}.
\section{Modulational instability classification of the SCW}\label{sec2}
In this section we recall briefly the instability classification, introduced by \cite{ioualalen_kharif1994}, of the fully nonlinear SCW within the framework of the potential Euler equations. \rouge{We focus on the classes associated with modulational instability.}
\\
For simplicity, we consider surface gravity waves on an inviscid, incompressible fluid of infinite depth where the flow is assumed irrotational. 
As is well-known, the primitive equations are for the surface displacement $\eta(x,y,t)$ and velocity potential $\phi(x,y,z,t)$ :
\begin{align}
&  \eta_t =  \phi_z - \nabla _h \eta \cdot \nabla _h \phi  & \mathrm{at}\: z = \eta \label{kinematic} \\
&  {{\phi}_t} =  - g\eta  - \frac{1}{2}\left( {\nabla _h \phi } \right)^2  - \frac{1}{2}\left( {{\phi}_z} \right)^2 & \mathrm{at}\: z = \eta \label{dynamic} \\
& \Delta \phi  = 0 & \mathrm{for}\: -\infty < z < \eta \label{Laplace}\\
 & \phi_z \rightarrow 0 & \mathrm{at}\: z \rightarrow -\infty \label{bottom}
\end{align}
where $g$ is the acceleration of gravity, the subscript denotes differentiation with respect to the variables, and $\nabla_h=\left(\partial_x,\partial_y \right)$ is the horizontal gradient operator. To put the equations into dimensionless form, $g$ and the wavenumber of the incident plane  waves $k_0$ are both unity.
\\
Short-crested waves are the simplest nonlinear solutions of equations (\ref{kinematic})-(\ref{bottom}) representing steadily traveling wave patterns, with the phase velocity $c$, doubly periodic in both horizontal $x$ and $y$ directions. 
They can be generated by two identical progressive plane wave trains of amplitude $A$ and $B$, intersecting at an angle $2\theta$, or by a reflection of a progressive plane wave of amplitude $A$ on a vertical sea-wall at an angle of incidence $\theta_w$,
i.e., $\theta_w=\pi/2-\theta$.
The derived SCW fields propagate along the sea-wall, the $x$ direction, and have diamond-shaped crest patterns. The values $\theta_w=\pi/2$ and $\theta_w=0^\circ$ are, respectively, the Stokes wave and the standing wave.
\\
\rouge{The geometry and angle conventions used throughout the paper are summarized in Fig.~\ref{fig:geometry}. The carrier wavevectors are $\mathbf{k}_A=(m,n)=(\cos\theta,\sin\theta)$ and $\mathbf{k}_B=(m,-n)=(\cos\theta,-\sin\theta)$; hence their crossing angle is $2\theta$, while $\theta_w=\pi/2-\theta$.}
\begin{figure}[h!]
\centering
\includegraphics[width=0.45\linewidth]{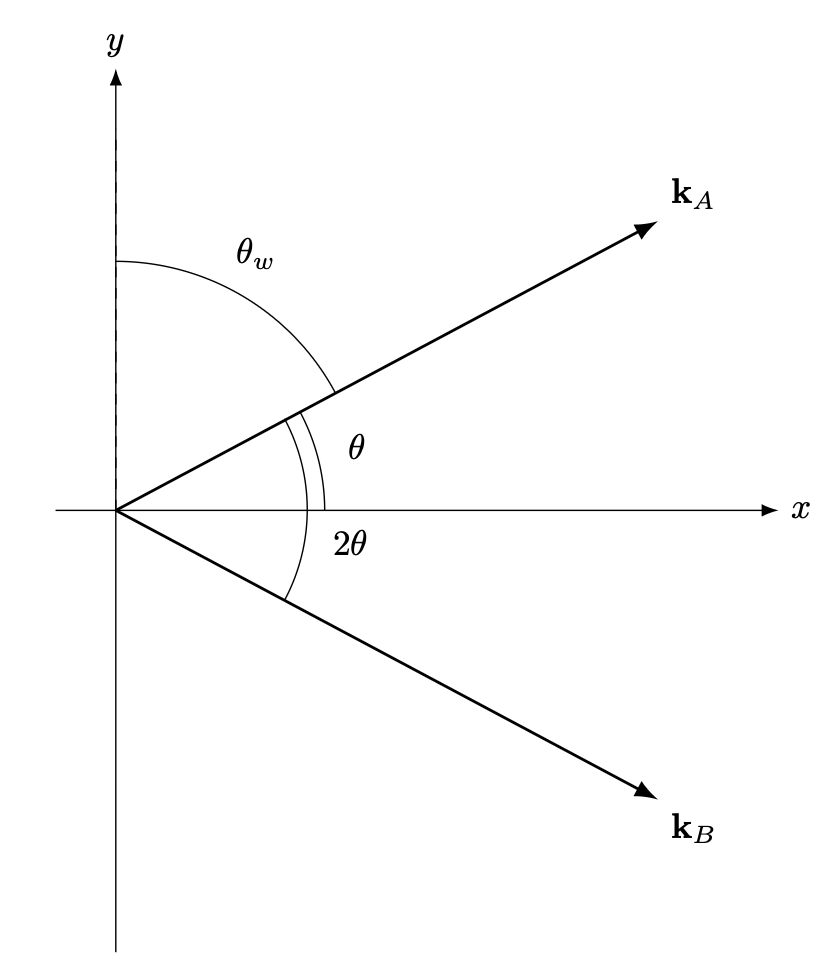}
\caption{\rouge{Geometry of the two identical incident wave trains. The SCW propagates along the $x$ direction; the carrier wavevectors $\mathbf{k}_A$ and $\mathbf{k}_B$ are symmetric about $x$, the crossing angle is $2\theta$, and $\theta_w=\pi/2-\theta$.}}
\label{fig:geometry}
\end{figure}
In the following, $\theta_w$ is used as a parameter to compare our results with those of \cite{ioualalen_kharif1994} and \cite{badulin1995}.
\\
\rouge{\cite{ioualalen_kharif1994} investigated the linear stability of fully nonlinear SCW in deep water in a frame moving with the phase velocity $c$, in which the SCW is steady. To study the stability of the basic state $(\bar{\phi},\bar{\eta})$, infinitesimal unsteady perturbations $(\phi',\eta')$ are introduced. The perturbed flow is}
\[\eta = \overline{\eta} +\eta', \qquad \phi = \overline{\phi} +\phi'.\]
 \\
Substituting this decomposition into equations (\ref{kinematic})-(\ref{bottom}) and linearizing gives a system of two coupled linear partial differential equations, with periodic coefficients, governing the spatio-temporal evolution of $\eta'$ and $\phi'$. The Floquet theory tells us that the general solution of the \rouge{linear PDEs} is of the following form
\begin{align*}
\eta'(X,y,t)   & = e^{-i \omega t} e^{i\left(pX+qy\right)} \sum_{\substack{j}} \sum_{\substack{k}} a_{jk} e^{i\left(j m X + k n y\right)}\\
\phi'(X,y,z,t) & = e^{-i\omega t} e^{i\left(pX+qy\right)} \sum_{\substack{j}} \sum_{\substack{k}} b_{jk} e^{i\left(j m X + k n y\right)} e^{\kappa_{jk}z}
 \end{align*}    
where $\omega$ is a complex frequency, $X=x-ct$, $m=\sin \theta_w$, $n=\cos \theta_w$ and \rouge{$\kappa_{jk}=\sqrt{(p+j m)^2+(q+k n)^2}$}. 
\\
The fundamental longitudinal and transverse wavenumbers of the basic wave are $m$ and $n$, respectively. Note that the summation takes into account the doubly periodic nature of the SCW. Inserting these expressions into the \rouge{linear PDEs} generates a generalized eigenvalue problem to be solved for eigenvalues $\omega$ and associated eigenvector components ($a_{jk},b_{jk}$). Since the eigenvalues always appear in complex-conjugate pairs, instability corresponds to $\Im(\omega)\neq 0$. Herein, $p$ and $q$ represent the longitudinal and transverse wavenumbers of the modulated harmonic perturbations. 
\\
For a vanishing wave steepness, the eigenvalues in the moving frame are
\[\omega_{jk}^s=-(p+jm)c+s[(p+jm)^2+(q+kn)^2]^{1/4},\]
with $s=\pm1$.
\\
Note the existence of a degeneracy with respect to $p$ and $q$
\[\omega_{jk}^s(p,q)=\omega_{j-M,k-N}^s(p+Mm,q+Nn), \quad (M,N) \in N^2.\]
 \cite{mclean1982} and \cite{ioualalen_kharif1994} emphasized that this degeneracy is artificial since the corresponding eigenvalues and eigenfunctions are physically the same and can be removed by imposing $0 \leq p < m$ and $0 \leq q <n$.
\\
\rouge{After removing the artificial degeneracy by restricting $(p,q)$ to the first Floquet cell, $0\le p<m$ and $0\le q<n$, the case $(p,q)=(0,0)$ corresponds to superharmonic perturbations with the same spatial periods as the basic SCW. Non-zero Floquet exponents $p$ and/or $q$ generate sideband (modulational) perturbations. When $p/m$ and $q/n$ are rational, the resulting perturbation is strictly subharmonic, with spatial periods that are integer multiples of those of the basic wave; otherwise it is quasiperiodic in the corresponding direction. In the present work we focus on the small-$p$, small-$q$ modulational regime.}
\\
Though it is rarely mentioned in the literature on the linear stability of SCW, subharmonic instabilities can be classified into two subclasses of quartet resonant interactions. This classification was introduced by \cite{ioualalen_kharif1994} within McLean's class I framework.
\rouge{Class Ia corresponds to resonant interactions involving the two fundamental SCW components and two perturbation modes. The resonance conditions are}
 \begin{align}
   \rouge{\mathbf{k}_A + \mathbf{k}_B = \mathbf{k}_{1} + \mathbf{k}_{2}, \qquad
   \omega_A+\omega_B = 2\omega_A=2\omega_B=\omega_{1} + \omega_{2}}
\label{classIa}
 \end{align}
\\
\rouge{where the two identical carriers have the same linear dimensionless frequency, $\omega_A=\omega_B=1$, with $\mathbf{k}_A=(m,n)$ and $\mathbf{k}_B=(m,-n)$. The perturbation modes are $\mathbf{k}_{1}=(m+p,n+q)$ and $\mathbf{k}_{2}=(m-p,-n-q)$.}
\rouge{In contrast, class Ib corresponds to two separate (degenerate) resonant interactions, each analogous to the familiar quartet resonance for a classical class-I plane-wave instability. For the branch associated with $\mathbf{k}_A$,}
 \begin{align}
  \rouge{2 \mathbf{k}_A = \mathbf{k}_{1} + \mathbf{k}_{2}, \qquad 2 \omega_A= \omega_{1} + \omega_{2}}
\label{classIb}
 \end{align}
\\
\rouge{with $\mathbf{k}_{1}=(m+p,n+q)$ and $\mathbf{k}_{2}=(m-p,n-q)$. By symmetry, an equivalent class-Ib quartet is associated with $\mathbf{k}_B$: $2\mathbf{k}_B=\mathbf{k}'_{1}+\mathbf{k}'_{2}$ and $2\omega_B=\omega'_{1}+\omega'_{2}$, with $\mathbf{k}'_{1}=(m+p,-n+q)$ and $\mathbf{k}'_{2}=(m-p,-n-q)$.}

\begin{figure}[h!]
\centering
(a)
\begin{minipage}{0.45\textwidth}
\centering
\includegraphics[width=\textwidth]{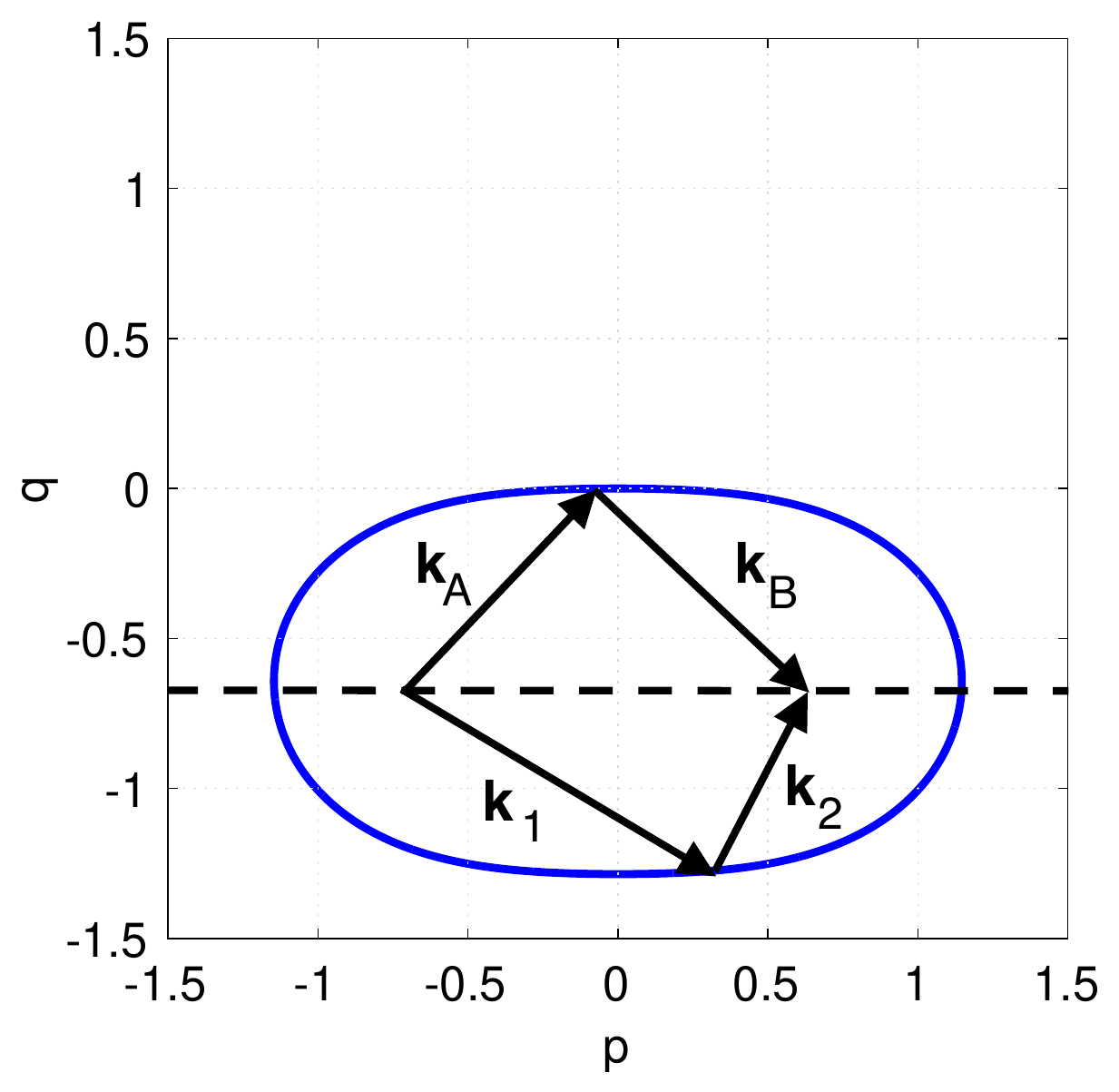}

\end{minipage}
(b)
\begin{minipage}{0.45\textwidth}
\centering
\includegraphics[width=\textwidth]{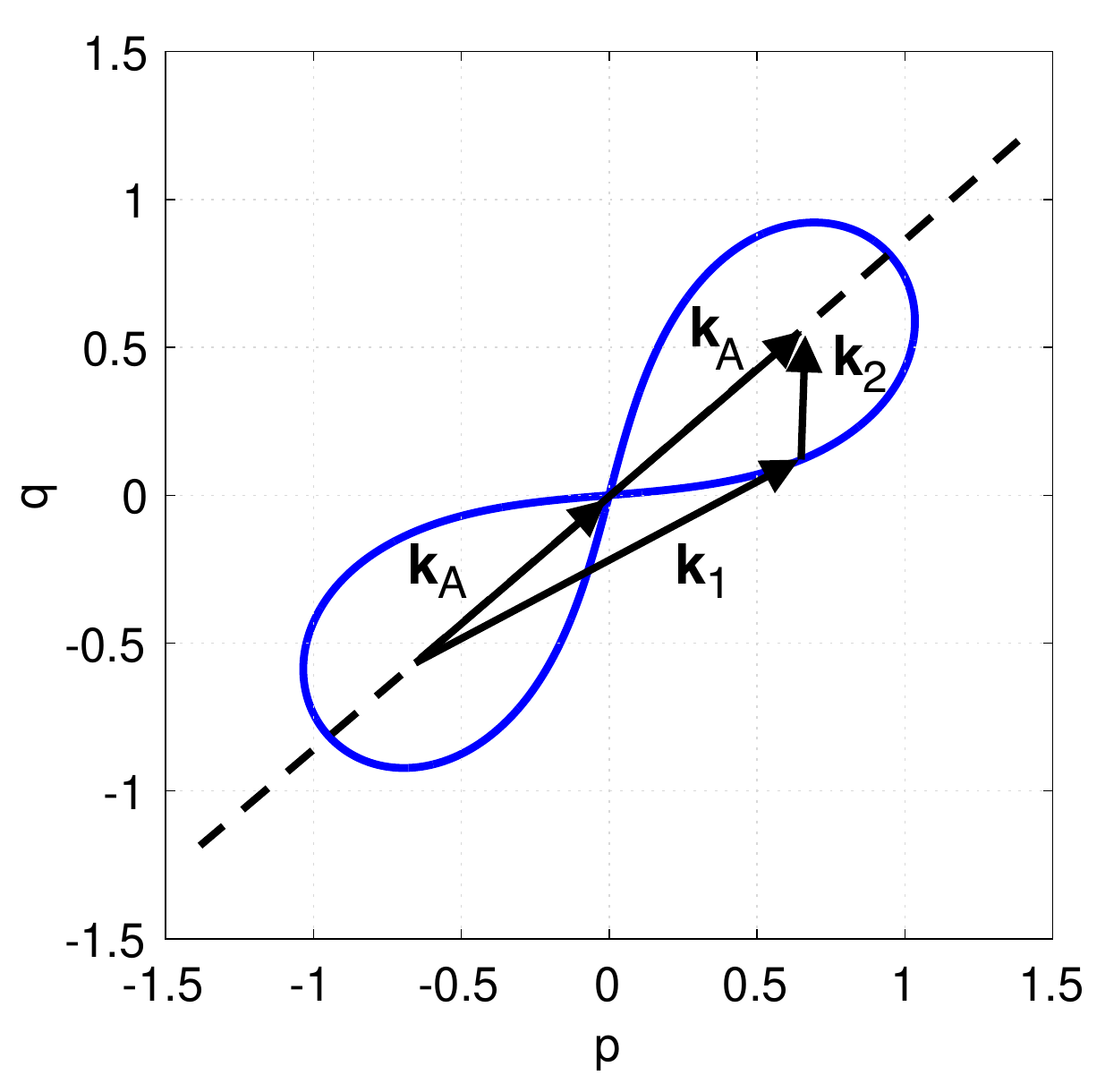}

\end{minipage}
\\[0.7cm]
(c)
\begin{minipage}{0.45\textwidth}
\centering

\includegraphics[width=\textwidth]{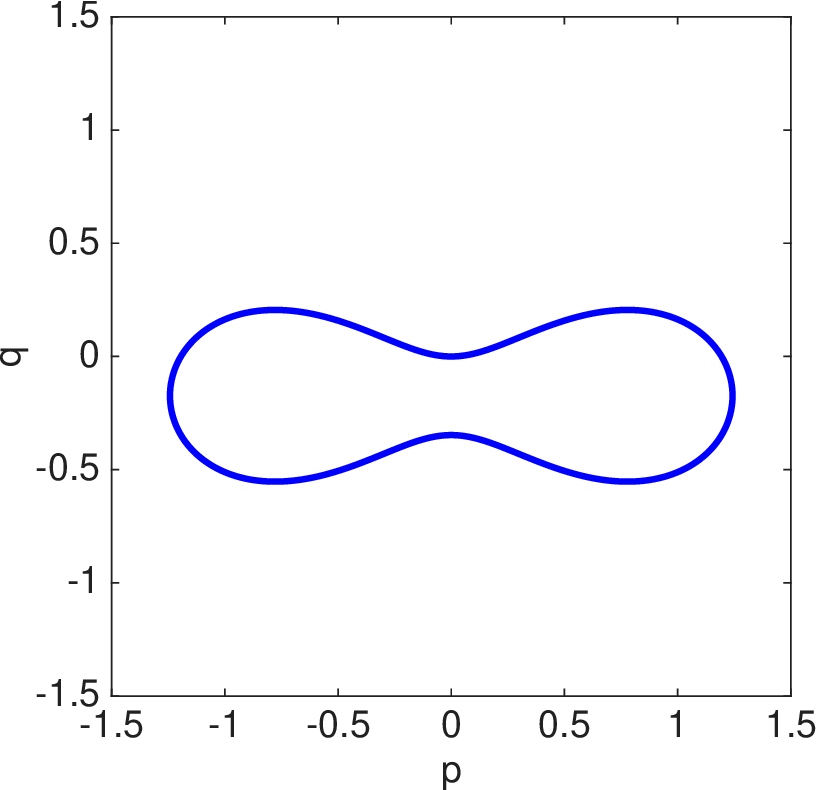}

\end{minipage}
(d)
\begin{minipage}{0.45\textwidth}
\centering
\includegraphics[width=\textwidth]{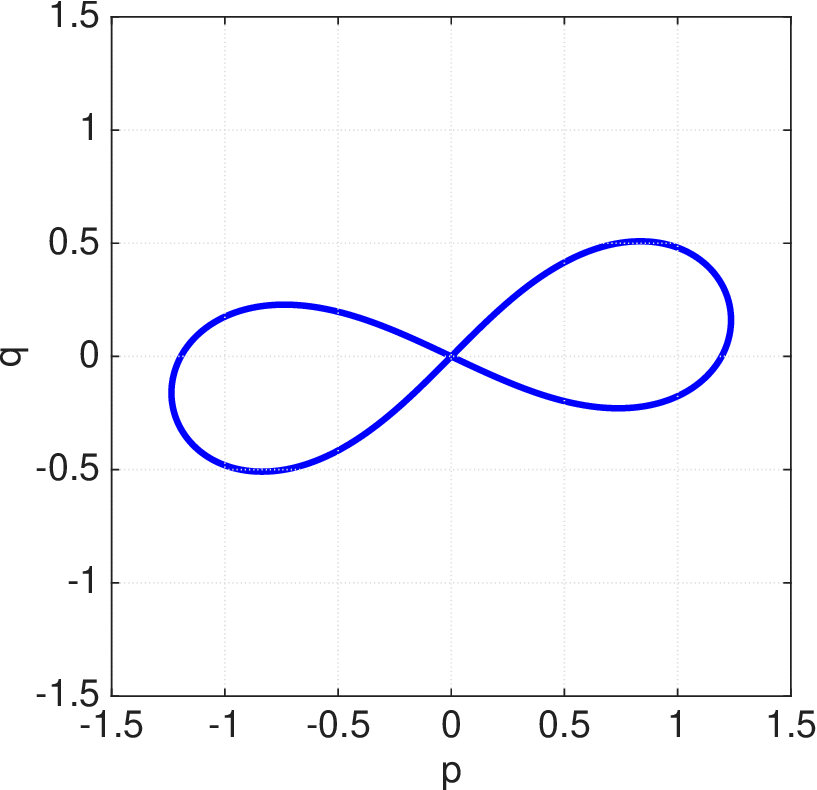}

\end{minipage}
\caption{\rouge{Linear resonance curves in the $(p,q)$ plane for the two angles used in the paper. Panels (a,b): $\theta_w=50^\circ$ ($\theta=40^\circ$). Panels (c,d): $\theta_w=80^\circ$ ($\theta=10^\circ$). The left and right panels correspond to classes Ia and Ib, respectively.}}
\label{fig1}
\end{figure}
\rouge{For a given incidence angle $\theta_w$, each resonance condition defines a linear resonance curve in the $(p,q)$ plane. Figure~\ref{fig1} displays both values used below, $\theta_w=50^\circ$ ($\theta=40^\circ$) and $\theta_w=80^\circ$ ($\theta=10^\circ$). In both cases the resonance curves are symmetric and pass through the origin only for the class Ib. The geometry changes markedly with angle: at $\theta_w=80^\circ$ the branches are more confined in the transverse direction, whereas at $\theta_w=50^\circ$ they occupy a broader range of $q$. This comparison makes explicit the strong influence of the crossing geometry on the locations of the class-Ia and class-Ib resonances.}
\\
The resonance curves obtained from the linear dispersion relation become thicker as the nonlinearity increases. As shown by \cite{ioualalen_kharif1994}, the onset of unstable zones is triggered by the increase of the SCW steepness and occurs in the vicinity of these curves. While subclasses coincide with the class I of McLean in the two-dimensional limit $(\theta_w= \pi/2)$, they differ for three-dimensional waves. The precise position of the resonance curves depends only on the values of $\theta_w$. 
\\
According to \cite{ioualalen_kharif1994}, who considered SCW wave steepness up to $\epsilon=0.3$, SCW admit three characteristic stability regimes.
 Ia-type instabilities are dominant for near-standing waves ($\theta_w$ close to $0^\circ$) for any wave steepness and for near-long-crested waves ($\theta_w$ close to $\pi/2$) up to $\epsilon=0.3$. In contrast, Ib-type instabilities are dominant at intermediate angles of three-dimensionality for any wave steepness. Extending their investigations to higher wave steepness, \cite{kimmoun1999b} confirmed their analysis for near-standing waves and fully three-dimensional waves. Still, they found that for near-long-crested waves, above $\epsilon=0.32$ dominant instabilities belong to the class IIa associated with quintet resonant interactions and are phase-locked with the SCW. Since in the CNLS framework, presented in the following section, only four-wave interactions are captured, instabilities of class II corresponding to five-wave interactions will not be discussed in this work. 
 \\
In the present study, we are concerned with results for modulational instabilities of SCW, and thus with the instability regions of classes Ia and Ib. Near the origin $(p, q) = (0,0)$ where resonance curves intersect, we can expect for some values of $\theta_w$ the occurrence of competition between class Ia and class Ib. In the following sections, two angles will be considered: $\theta_w=80^\circ$ and $\theta_w=50^\circ$.


\section{Stability analysis within the framework of the CNLS equations}\label{sec3}
As mentioned in the introduction, earlier analytical studies of modulational instabilities of two-phase wave trains have actually focused on weakly nonlinear models assuming either narrow-banded waves or no constraint on the bandwidth modulation. For SCW, the most popular model is by far the coupled NLS equations (CNLS) for weakly nonlinear and narrow-banded crossing wavetrains.\\
The aim of this section is twofold: (i) to interpret the modulational instability of SCW, provided by the CNLS system, within the framework of classes Ia and Ib and (ii) to compare the growth rate of instability provided by the CNLS system with those given by  \cite{ioualalen_kharif1994} and \cite{badulin1995} who used the Euler equations and the Zakharov equation, respectively.
\\
To reconcile this weakly nonlinear approach for the linear stability of SCW with the numerical results of \cite{ioualalen_kharif1994} and \cite{badulin1995}, we first recall here the following set of the CNLS equations:   
\begin{align}
&  i \left(A_{t} + C_{x} A_{x} + C_{y} A_{y} \right)  + \alpha A_{xx} + \beta A_{yy} +\gamma A_{xy} + \left(\xi |A|^{2} + \zeta |B|^{2}\right)A  = 0  \label{CNLS1_sym}\\ 
&  i\left(B_{t} + C_{x} B_{x} - C_{y} B_{y} \right) + \alpha B_{xx} + \beta B_{yy} -\gamma B_{xy} + \left(\xi |B|^{2} + \zeta |A|^{2}\right)B =  0  \label{CNLS2_sym}
\end{align}
To deal with dimensionless equations, we recall that the gravitational acceleration and the \rouge{wavenumbers} of the incident plane waves are both unity. $A$ and $B$ represent the distinct dimensionless (complex) amplitude envelopes of the two fundamental crossing wave trains. The dimensionless fundamental wave vectors are $(m,n)$ and $(m,-n)$,  and the dimensionless carrier frequency is unity. The components of the dimensionless SCW group velocity are $C_x=m/2$ and $C_y=n/2$, and $\alpha,~\beta$ and $\gamma$ are the dimensionless linear dispersion coefficients, whereas $\xi$ and $\zeta$ are the dimensionless self-interaction and crossing-interaction coefficients, respectively. The expressions of these coefficients can be found in \cite{onorato2006,shukla2006}, amongst others, and their dimensionless expressions are the following, 
 \[{\alpha=\frac{(2n^2-m^2)}{8},}\]
\[{\beta=\frac{(2m^2-n^2)}{8},}\]
\[{\gamma=-\frac{3 mn}{4},}\]
\[{\xi=-\frac{1}{2},}\]
 and
 \[{\zeta=-\frac{\left(m^5-m^3n^2-3mn^4-2m^4
+2m^2n^2+2n^4\right)}{(m-2)}.}\]
\\
\rouge{Our notation for the crossing-interaction coefficient differs from that of \cite{onorato2006}. In their CNLS equations the cross-phase term is written as $2\zeta_{\mathrm{O}}|B|^2A$ (and symmetrically for $B$), whereas here the full coefficient multiplying $|B|^2A$ is denoted by $\zeta$. In addition, our equations are written after multiplication by $i$, which reverses the sign of the nonlinear coefficients. Consequently, $\zeta=-2\zeta_{\mathrm{O}}$ in the present convention. This is a difference of notation and sign convention, not a correction of \cite{onorato2006}.}
\\
To leading order in nonlinearity, the surface elevation can be expressed as
\begin{align} 
& \eta \approx  \eta_A +\eta_B =\Re\left( A e^{i\theta_A} +  B e^{i\theta_B} \right)
\label{eq:eta}
\end{align}
where $\theta_A=\left(m x+ n y-t\right)$, $\theta_B=\left(m x - n y-t\right)$.
\\
As is well-known, in this framework a SCW corresponds to the following uniform two-phase solution of the CNLS equations,
\begin{align}
&   \overline{A} =A_0 e^{i\left( \xi  A_0^2 + \zeta B_0^2\right)t+i\phi_A} \\
&   \overline{B} =B_0 e^{i\left( \xi  B_0^2 + \zeta A_0^2\right)t+i\phi_B} 
\end{align}
where $A_0,B_0,\phi_A$ and $\phi_B$ are real. This solution shows the familiar result that the frequency change of each mode depends upon the amplitude of the other mode in the two-phase system. Its linear stability analysis can be carried out classically by writing
\begin{align}
&   A =\left[ A_0 +u_a+iv_a\right] e^{i\left(\xi A_0^2 +  \zeta B_0^2\right)t+i\phi_A} \\
&   B =\left[ B_0 +u_b+iv_b\right]  e^{i\left(\xi B_0^2 +  \zeta A_0^2\right)t+i\phi_B} 
\end{align}
and substituting in equations (\ref{CNLS1_sym}-\ref{CNLS2_sym}). Then, assuming small amplitude envelope perturbations in the form, 
\begin{align}
&    \left(u_a,v_a,u_b,v_b\right) =  \left(U_a,V_a,U_b,V_b\right)e^{i\left(p x+q y-\Omega t\right)} 
\end{align}
where $(p, q)$ are real-valued longitudinal and transverse wavenumbers in a Fourier representation. Linearization of the equations leads to a system of four linear, homogeneous, algebraic equations for the complex constants $\left(U_a,V_a,U_b,V_b\right)$. This system admits non-trivial solutions if and only if $\Omega$ is a root of the following quartic equation
\begin{align}
&   \left[ \tilde{\Omega}_{-}^2 - \Omega_A^2 \right]  \left[ \tilde{\Omega}_{+}^2- \Omega_B^2\right] - \Omega_c^4 =0 \label{quartic1}
\end{align}
where
\begin{align*}
&   \tilde{\Omega}_\pm = \Omega -C_x p  \pm C_y q   \\ 
&   \Omega_A^2 = \left( \alpha p^2+\beta q^2 +\gamma p q\right) \left( \alpha p^2+\beta q^2 +\gamma p q - 2 \xi A_0^2\right)   \\ 
& \Omega_B^2 = \left( \alpha p^2+\beta q^2 -\gamma p q\right) \left( \alpha p^2+\beta q^2 -\gamma p q - 2 \xi B_0^2\right)\\
& \Omega_c^4 =4\zeta ^2 A_0^2 B_0^2\left( \alpha p^2+\beta q^2 -\gamma p q\right) \left( \alpha p^2+\beta q^2 +\gamma p q\right) 
\end{align*}
Note that $\Omega_A^2$ and $\Omega_B^2$ in Eq.(2) of \cite{shukla2006} are given incorrectly. 
\\
Restricting these equations to the case of 1D modulations travelling in the direction along which group velocity projections of the two plane waves overlap (i.e., in the x-direction) and noting $\tilde{\Omega} = \Omega -C_x p$, the quartic equation (\ref{quartic1}) becomes
\begin{align}
&   \left[ \tilde{\Omega}^2 - \Omega_A^2 \right]  \left[ \tilde{\Omega}^2- \Omega_B^2\right] - \Omega_c^4 =0
\end{align}
\rouge{where, for $q=0$,}
\[
\rouge{\Omega_A^2=\alpha p^2\left(\alpha p^2-2\xi A_0^2\right),\qquad
\Omega_B^2=\alpha p^2\left(\alpha p^2-2\xi B_0^2\right),\qquad
\Omega_c^4=4\alpha^2p^4\zeta^2A_0^2B_0^2.}
\]
\rouge{The solutions can then be written explicitly as}
\begin{align}
  \tilde{\Omega}   & =  \pm \sqrt{ \frac{1}{2}\left( \Omega_A^2 +\Omega_B^2 \right) \pm \frac{1}{2} \sqrt{\left(\Omega_B^2-\Omega_A^2\right)^2 +4 \Omega_c^4} } \nonumber \\ 
& =  \pm \sqrt{ \alpha p^2 \left[\left(\alpha p^2-\xi(A_0^2+B_0^2)\right) \pm \sqrt{\xi^2\left(A_0^2-B_0^2\right)^2 + 4\zeta ^2 A_0^2 B_0^2} \right]}  
\label{dispersion_onorato2006}
\end{align} 
in agreement with the analytical expression of \cite{onorato2006}. 
\\
\subsection{\rouge{Class Ia instability}}
\rouge{We first consider class Ia instability, namely one-dimensional modulational perturbations travelling in the direction along which the group-velocity projections overlap. We set $A_0=B_0$, corresponding to the SCW solution.} Equation (\ref{dispersion_onorato2006}) becomes
\begin{equation}
\tilde{\Omega}^2=\alpha^2 p^4-2\alpha p^2(\xi \pm|\zeta|)A_0^2
\label{dispersion_reduite}
\end{equation}
The necessary condition for instability of the SCW solution is
\[\alpha(\xi\pm|\zeta|)>0 \]
\rouge{The condition $\alpha(\xi-|\zeta|)>0$ is fulfilled for $55^{\circ}<\theta_w<90^{\circ}$ because $\alpha<0$. Consequently, $\alpha\xi>0$ is a necessary condition for class-Ia instability in this interval. The second condition $\alpha(\xi+|\zeta|)>0$ is satisfied for $0^{\circ}<\theta_w<22^{\circ}$ because $\xi+|\zeta|>0$ and $\alpha>0$.}
\newline
\rouge{For $22^{\circ}<\theta_w<55^{\circ}$, $\alpha(\xi\pm|\zeta|)<0$ because $\alpha>0$ and $\xi\pm|\zeta|<0$. The CNLS system is therefore defocusing with respect to these longitudinal modulations, which are linearly stable in this reduced model.}
\vspace{0.2cm} 
\newline
Maximal values of $\tilde{\Omega}$ are reached for $p=p_{max}$ satisfying 
\[p_{max}^2=\frac{\xi +|\zeta|}{\alpha}A_0^2 \qquad \mathrm{with} \qquad 0^{\circ}<\theta_w<22^{\circ} \]
and
\[p_{max}^2=\frac{\xi -|\zeta|}{\alpha}A_0^2 \qquad \mathrm{with} \qquad 55^{\circ}<\theta_w<90^{\circ} \]
Let us substitute these expressions in equation (\ref{dispersion_reduite}),
\[\tilde{\Omega}_{max}=\pm i(\xi+|\zeta|) A_0^2   \qquad \mathrm{with} \qquad 0^{\circ}<\theta_w<22^{\circ} \]
and 
\[\tilde{\Omega}_{max}=\pm i(\xi-|\zeta|) A_0^2   \qquad \mathrm{with} \qquad 55^{\circ}<\theta_w<90^{\circ} \]
Dimensionless maximal growth rates of instability of class Ia instability are the following,
\[\Gamma_{max}= | \xi+|\zeta| |A_0^2  = (|\zeta|-|\xi|)A_0^2, \qquad 0^{\circ}<\theta_w<22^{\circ}    \]
with $p_{max}=\sqrt{\frac{(\xi+|\zeta|)}{\alpha}}\,A_0$,
\[\Gamma_{max}= | \xi-|\zeta| |A_0^2  = (|\xi|+|\zeta|)A_0^2, \qquad 55^{\circ}<\theta_w<90^{\circ}    \]
with $p_{max}=\sqrt{(\xi-|\zeta|)/\alpha} \,A_0$.
\newline
\rouge{These two expressions apply in disjoint angular intervals and therefore do not represent two competing maxima at the same value of $\theta_w$. Their numerical magnitudes should be compared only after evaluating the angle-dependent coefficient $\zeta(\theta_w)$ in the corresponding interval.}
\newline
\rouge{As found by \cite{ioualalen_kharif1994}, the longitudinal and transverse wavenumbers of the most unstable class-Ia perturbation are $p=p_{max}$ and $q=0$.}
\vspace{0.15cm}
\newline
\subsection{\rouge{Class Ib instability}}
\label{sec:classIb}

\rouge{We now consider class Ib instability, for which the dominant one-dimensional
	modulation propagates along one of the two incident wave trains. We focus first on the
	branch associated with the carrier wavevector $\mathbf{k}_A$. As found by
	\cite{ioualalen_kharif1994}, the most unstable class-Ib perturbation lies on the symmetry
	axis of the corresponding resonance curve and satisfies
	\[
	q=p\tan\theta=\frac{p}{\tan\theta_w}.
	\]
	The associated resonant quartet involves $\mathbf{k}_A$ and its two sidebands. By
	symmetry, an equivalent class-Ib branch is obtained by interchanging $A$ and $B$.}

\rouge{An important property of the CNLS system is that it admits an exact class of
	solutions for which the modulus of the second envelope is uniform in space and remains
	constant in time. We therefore write}
\[
\rouge{
	B(x,y,t)=B_0\,e^{i\phi_B(x,y,t)},
	\qquad |B(x,y,t)|=B_0 ,
 \qquad \phi_B(x,y,t=0)=0 ,
}
\]
\rouge{where $B_0$ is constant. Within this solution class, the evolution induced by the
	second CNLS equation changes only the phase $\phi_B$ of $B$; in particular, the term
	$\zeta |A|^2B$ contributes to the phase evolution of $B$ but does not modify its
	modulus. Thus $B$ should not be regarded as a frozen complex envelope: its phase may
	evolve, while its amplitude remains constant.}

\rouge{For the class-Ib branch associated with $\mathbf{k}_A$, we introduce the
	coordinate along the direction of propagation of this carrier,}
\begin{equation}
	\rouge{
		z=x\cos\theta+y\sin\theta .
	}
	\label{eq:z_classIb}
\end{equation}
\rouge{For fields depending on $(z,t)$, the equation governing $A$ becomes}
\begin{equation}
	\rouge{
		i\left(A_t+\frac{1}{2}A_z\right)
		-\frac{1}{8}A_{zz}
		-\frac{1}{2}|A|^2A
		+\zeta |B|^2A=0 .
	}
	\label{eq:Ib_A_with_B}
\end{equation}

\rouge{Since $|B|=B_0$ for the exact solution class considered here, the coupling term
	in Eq.~\eqref{eq:Ib_A_with_B} is simply}
\[
\rouge{
	\zeta |B|^2A=\zeta B_0^2A ,
}
\]
\rouge{that is, a uniform nonlinear frequency shift. It can therefore be removed exactly
	by the gauge transformation}
\begin{equation}
	\rouge{
		A(z,t)=\widetilde A(z,t)\,
		\exp\!\left(i\zeta B_0^2t\right).
	}
	\label{eq:gauge_classIb}
\end{equation}
\rouge{Substitution into Eq.~\eqref{eq:Ib_A_with_B} gives}
\begin{equation}
	\rouge{
		i\left(\widetilde A_t+\frac{1}{2}\widetilde A_z\right)
		-\frac{1}{8}\widetilde A_{zz}
		-\frac{1}{2}|\widetilde A|^2\widetilde A=0 .
	}
	\label{eq:Ib_after_gauge}
\end{equation}
\rouge{Finally, in the frame moving with the group velocity of the carrier
	$\mathbf{k}_A$, namely with}
\[
\rouge{
	Z=z-\frac{t}{2},
}
\]
\rouge{Eq.~\eqref{eq:Ib_after_gauge} reduces exactly to the standard scalar
	$1+1$D nonlinear Schr\"odinger equation}
\begin{equation}
	\rouge{
		i\widetilde A_t
		-\frac{1}{8}\widetilde A_{ZZ}
		-\frac{1}{2}|\widetilde A|^2\widetilde A=0 .
	}
	\label{dimensionless_NLS_Class_Ib_Max}
\end{equation}

\rouge{The absence of $B$ from Eq.~\eqref{dimensionless_NLS_Class_Ib_Max} is therefore
	not obtained by neglecting the second envelope. Rather, it follows from the exact
	constant-modulus class described above: the phase of $B$ may evolve under the action
	of $A$, but the $A$ equation is insensitive to this phase because the coupling involves
	$B$ only through $|B|^2$. The cross-phase contribution of $B$ is consequently removed
	exactly by the gauge transformation~\eqref{eq:gauge_classIb}.}

\rouge{The standard modulational-instability result for
	Eq.~\eqref{dimensionless_NLS_Class_Ib_Max} therefore applies directly. The
	dimensionless maximal growth rate is}
\[
\rouge{
	\Gamma_{\max}=\frac{A_0^2}{2},
}
\]
\rouge{and it is attained for a modulation wavenumber}
\[
\rouge{
	\sqrt{p^2+q^2}=2A_0 .
}
\]
\rouge{Using $q=p\tan\theta$, one obtains}
\[
\rouge{
	p_{\max}=2A_0\cos\theta,
	\qquad
	q_{\max}=2A_0\sin\theta .
}
\]
\rouge{Hence, within this exact class-Ib branch of the CNLS system, the maximal growth
	rate is independent of the crossing angle, whereas the orientation and Cartesian
	components of the most unstable modulation wavenumber depend on $\theta$. The same
	construction holds for the symmetric class-Ib branch associated with $\mathbf{k}_B$,
	with the roles of $A$ and $B$ interchanged.\\
	Finally, note that the maximum instability growth of the scalar NLS equation agrees well with those obtained using Euler and Zakharov equations as shown in Fig. \ref{fig:comp_IK_Badulin_CNLS} b), in the limit $\epsilon\to0$.
	}
\vspace{0.20cm}
\newline
Fig. $\ref{fig:comparison:CNLS:Euler}$ compares the dimensionless growth rate of instability of class Ia as functions of the dimensionless longitudinal wave number $p$, when $A_0=B_0$ \rouge{which corresponds to a SCW} and $\theta_w=80^{\circ}$ ($\theta=10^{\circ}$), for different values of the wave steepness $\epsilon= 2 A_0$. The blue curves correspond to predictions from the CNLS system and show a clear, systematic dependence on the wave steepness $\epsilon$: as $\epsilon$ increases from 0.05 (lowest curve) through 0.1, 0.15, 0.2, and up to 0.25 (highest curve), both the maximum growth rate and the range of unstable \rouge{wavenumbers} expand significantly.
 This behavior is fully consistent with the physical expectation that stronger nonlinearity enhances modulational instability, leading to faster exponential growth and destabilization over a broader spectral band. Each CNLS curve exhibits a well-defined maximum at intermediate values of $p$, followed by a sharp cutoff beyond which the instability vanishes. 
\begin{figure}[h!]
\begin{center}
\includegraphics[scale=0.46]{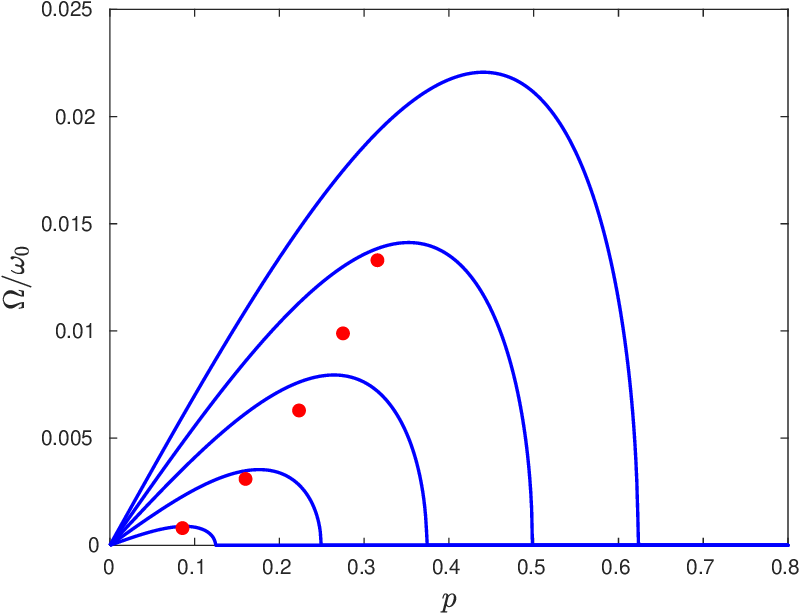}
\end{center}
\caption{a) Dimensionless growth rates of modulational instabilities of class Ia of short-crested waves as functions of the longitudinal wave number $p$. Blue curves show predictions from the CNLS system for increasing wave steepness $\epsilon=0.05,0.1,0.15,0.2,0.25$ (from bottom to top). \rouge{Red dots correspond to the maximum growth rates obtained from the exact stability analysis of \cite{ioualalen_kharif1994}.} $\theta_w=80^\circ$ ($\theta=10^\circ$). 
}
\label{fig:comparison:CNLS:Euler}
\end{figure}
To check the accuracy of the growth rates obtained with equation (\ref{dispersion_onorato2006}), we have superimposed red dots on the curves of Fig. $\ref{fig:comparison:CNLS:Euler}$, which represent the exact maximum growth rates of class Ia instabilities, which have been computed by \cite{ioualalen_kharif1994} as a function of the incident angle $\theta_w$ for different values of the wave steepness $\epsilon$ (see their Fig. 10). In fact, these authors showed that when $\theta_w=80^{\circ}$ the dominant instability belongs to class Ia with $p\neq N m$ and $q = 0$, which correspond to disturbances that are subharmonic in the x-direction and superharmonic in the y-direction. Unfortunately, the corresponding variation of dominant $p$ values versus $\epsilon$ was not reported for the case of interest here, $\theta_w=80^{\circ}$, and we therefore used the same empirical second-order polynomial as \cite{fuhrman2006numerical} (see their eq. 4.8). 
One can see in Fig. $\ref{fig:comparison:CNLS:Euler}$ that for small wave steepness the Euler-based results align closely with the CNLS curves, both in magnitude and in the location of peak growth, indicating that the weakly nonlinear CNLS framework remains quantitatively accurate well beyond its strict asymptotic regime.
As the steepness increases, $\epsilon > 0.1$, increasing deviations become visible, especially near the maxima, which can be interpreted as the onset of higher-order nonlinear effects or mode coupling mechanisms that are not fully captured by the leading-order CNLS model. It should be noted that the dispersive coefficient $\alpha$ vanishes when $\theta_w=\arctan\sqrt{2} \approx 55^\circ \, (\theta \approx 35^\circ)$ and changes sign through this critical value: the CNLS system goes from focusing to defocusing, meaning that class Ia instability restabilizes. This behavior was observed by \cite{ioualalen_kharif1994}, too.
\\
{We have also compared maximal growth rates of instability computed with the CNLS system with those obtained with the Euler equations (\cite{ioualalen_kharif1994}) and the Zakharov equation (\cite{badulin1995}), for increasing wave steepness $\epsilon$. The results are presented in Table \ref{tab:euler_zakharov_cnls} for $\theta_w=50^\circ$. For this angle, class Ia instability disappears, and the dominant instability is of class Ib. Note that \cite{ioualalen_kharif1994} did not present stability diagrams for this value of $\theta_w$.
\rouge{For small steepness, $\epsilon=0.05$, the three models give close values of the growth rate, consistent with the expected agreement in the weakly nonlinear regime.} As $\epsilon$ increases, differences between the models become more visible. The Zakharov equation results remain very close to the Euler ones, although they are slightly smaller for larger values of $\epsilon$. This suggests that the Zakharov equation captures the main nonlinear behavior of the Euler equations with good accuracy. In contrast, the CNLS values grow faster and become significantly larger for $\epsilon \geq 0.15$, showing that CNLS predicts stronger growth in this range. Unfortunately, \cite{badulin1995} and \cite{ioualalen_kharif1994} have not reported maximum growth rate locations in the $(p,q)$ plane.}
\begin{table}[h!]
\centering
\large
\begin{tabular}{c|ccc}
\hline
$\epsilon$ & Euler equations & Zakharov equation & CNLS equations\\
\hline
0.05 & 3.29 & 3.29 & 3.12 \\
0.10 & 10.60 & 10.60 & 12.50 \\
0.15 & 24.57 & 23.89 & 28.12 \\
0.20 & 41.20 & 39.75 & 50.00 \\
\hline
\end{tabular}
\caption{Dimensionless maximal growth rates $\times 10^4$ for class Ib instability with $\theta_w=50^\circ$ ($\theta=40^\circ$).
Comparison between values of Euler, Zakharov, and CNLS equations for different wave steepnesses $\epsilon$.}
\label{tab:euler_zakharov_cnls}
\end{table}
\\
\rouge{Figure~\ref{fig:resonance_short_crested_CNLS} shows the CNLS instability growth rate in the $(p,q)$ plane for $\theta_w=50^\circ$ ($\theta=40^\circ$) and $\theta_w=80^\circ$ ($\theta=10^\circ$), with $\epsilon=0.1$. We identify the branches by the resonance geometry established in Sec.~\ref{sec2}: class Ia has its dominant modulation on $q=0$, corresponding to modulation along the direction of overlapping group-velocity projections, whereas the class-Ib maxima lie on the symmetry lines $q=\pm p/\tan\theta_w$, corresponding to modulation along either incident wave train. The red dots indicate the dominant maxima. For $\theta_w=50^\circ$ the class-Ia branch is absent and the dominant maximum is class Ib; for $\theta_w=80^\circ$ class Ia and class Ib coexist, with class Ia dominant.}
\begin{figure}[h!]
    \centering
        a) \includegraphics[width=0.43\textwidth]{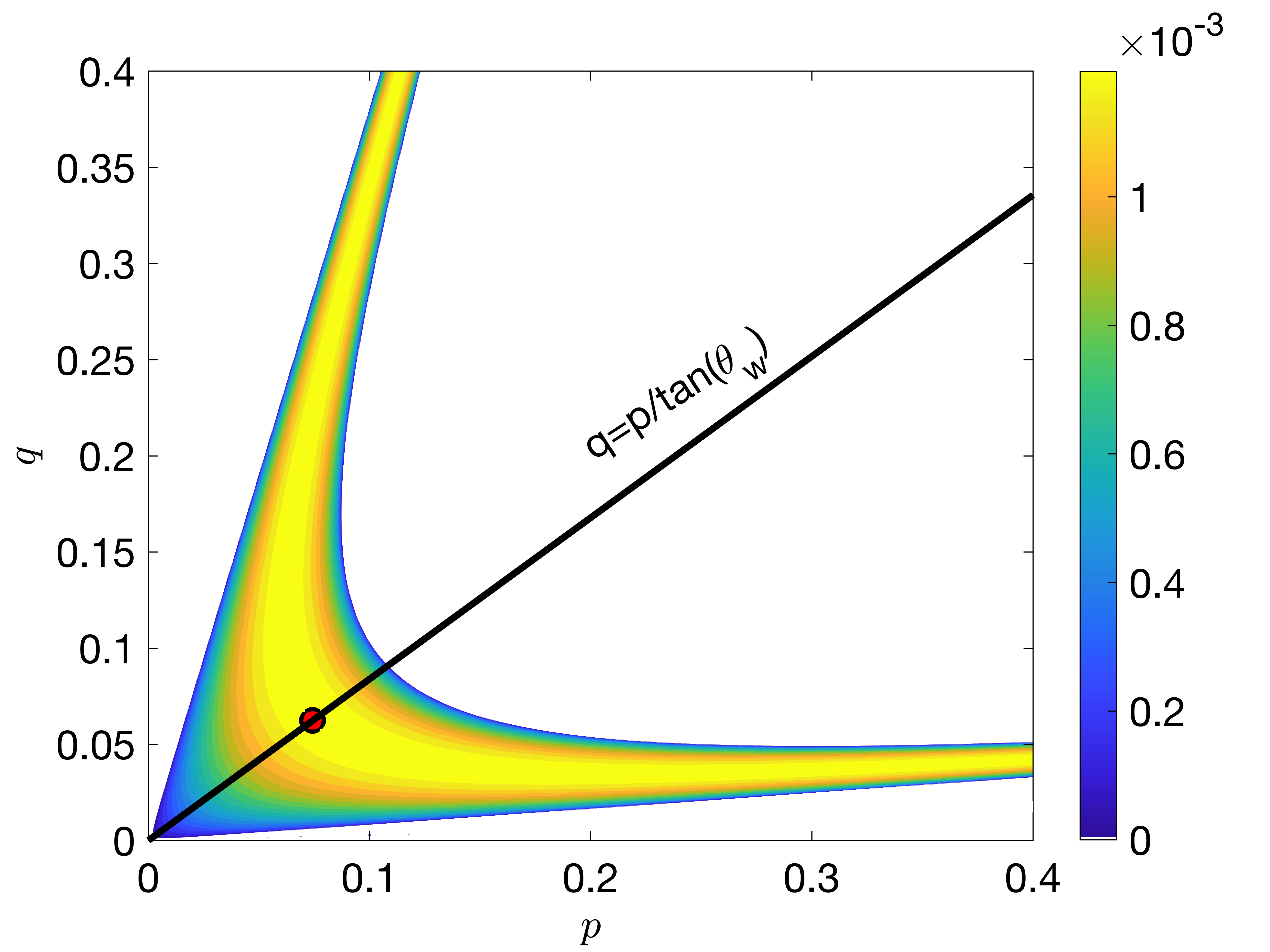}
        b) \includegraphics[width=0.49\textwidth]{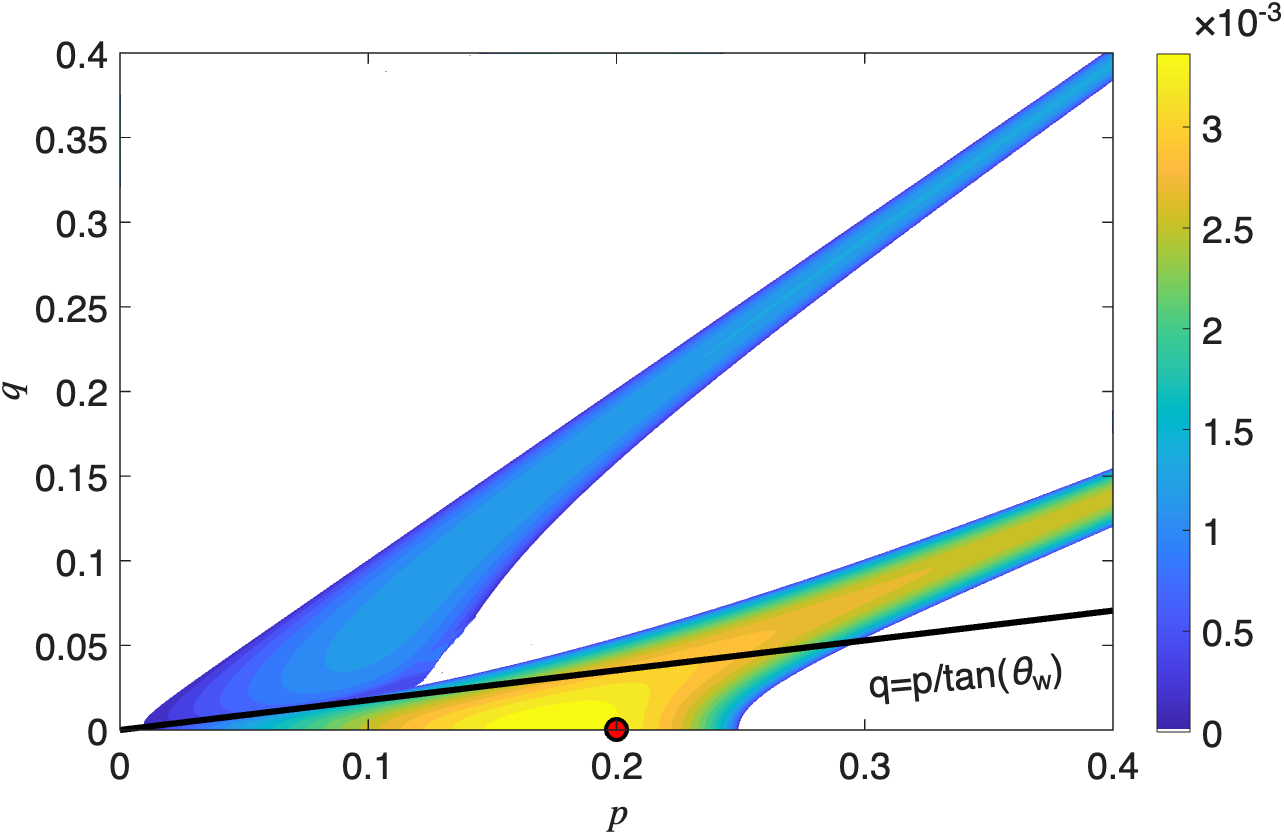}
    \caption{Stability diagram: distribution, in the $(p,q)$ plane, of the instability growth rates computed from the CNLS equations for SCW with $\epsilon=0.1$. The growth rates are normalized by the angular frequency of the carrier waves. Panels a) and b) correspond to $\theta_w=50^\circ \, (\theta=40^\circ)$ and $\theta_w=80^\circ \, (\theta=10^\circ)$, respectively. The location of the maximum growth rate is indicated by a red dot. Note that the maximum of instability of class Ia is located on the $q=0$ axis while that of class Ib is on the symmetry axis of the equation $q=p/\tan \theta_w$.}
    \label{fig:resonance_short_crested_CNLS}
\end{figure}
\\
\rouge{The identification does not rely on the colour map alone. It follows from the position and symmetry of each unstable lobe relative to the resonance curves of Fig.~\ref{fig1}. Lobes centred on $q=0$ are associated with the class-Ia condition $\mathbf{k}_A+\mathbf{k}_B=\mathbf{k}_1+\mathbf{k}_2$, whereas lobes centred on $q=\pm p/\tan\theta_w$ are associated with the two degenerate class-Ib conditions $2\mathbf{k}_{A,B}=\mathbf{k}_1+\mathbf{k}_2$. Thus the CNLS stability diagrams reproduce the expected qualitative organisation of the two quartet-resonance classes in the small-modulation region. At $\theta_w=50^\circ$ the class-Ia lobe is absent, consistently with the exact Euler results of \cite{ioualalen_kharif1994}; at $\theta_w=80^\circ$ both classes coexist and class Ia is dominant. To the best of our knowledge, this explicit class-Ia/class-Ib interpretation of the CNLS stability diagram has not previously been stated in this form.}
\\
\begin{figure}[h!]
    \centering
        a) \includegraphics[width=0.46\textwidth]{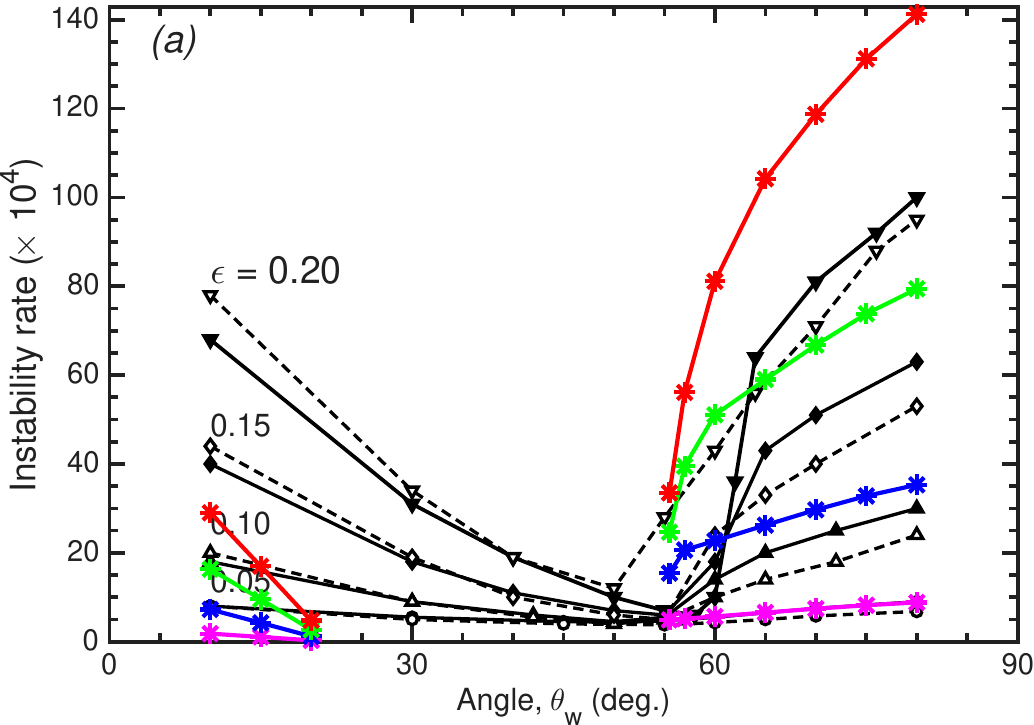}
        b) \includegraphics[width=0.46\textwidth]{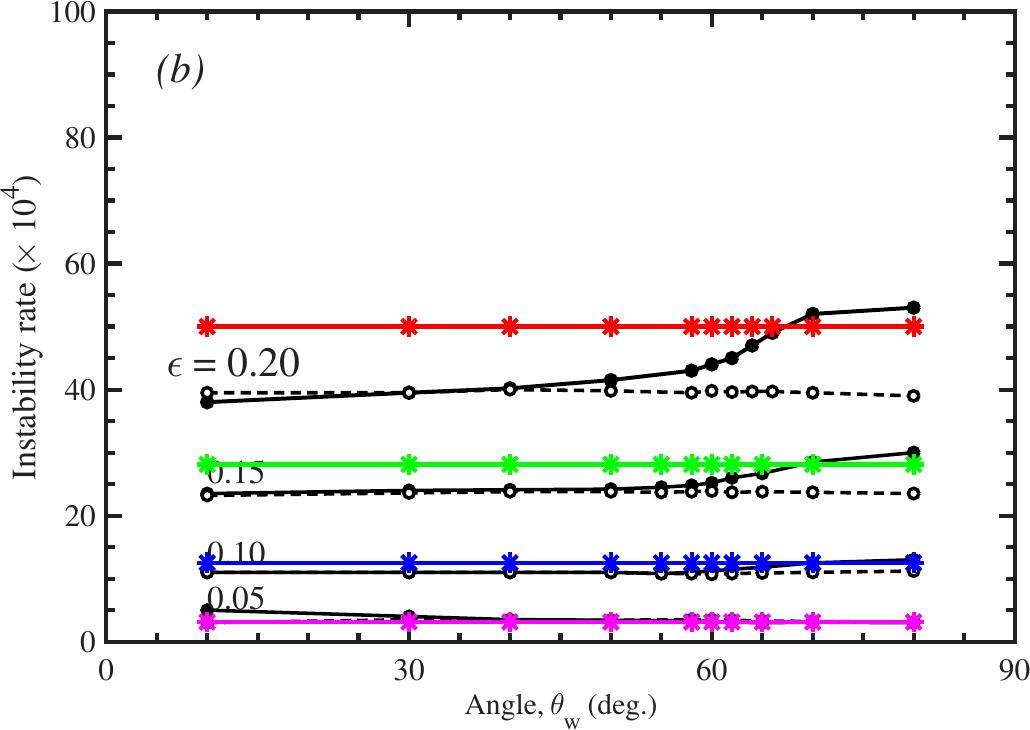}
    \caption{Dimensionless maximal instability growth rates against $\theta_w$ for different wave steepnesses $\epsilon$. Comparisons of CNLS system (in red, green, blue, and magenta), the Zakharov equation (black empty symbols), and the Euler equations (black filled symbols). a) Class Ia. \rouge{Note that here the smallest growth rate is $3\times10^{-5}$ for $\epsilon=0.05$ and $\theta_w=20^\circ$}; b) Class Ib.}
    \label{fig:comp_IK_Badulin_CNLS}
\end{figure}
\\
\rouge{Figure~\ref{fig:comp_IK_Badulin_CNLS} compares the dimensionless maximal growth rates of classes Ia and Ib predicted by the CNLS system, the Zakharov equation, and the Euler equations for several SCW steepnesses. For class Ib, the CNLS values agree well with the Zakharov and Euler values at weak steepness over the range of $\theta_w$ shown. The quantitative discrepancy increases as $\epsilon$ increases, as also seen in Table~\ref{tab:euler_zakharov_cnls}. In the Zakharov results of \cite{badulin1995}, accounting for the interaction of nearby class-Ia and class-Ib resonances yields an angular trend similar to that of the Euler calculation. 
\\
For class Ia and $\theta_w>55^{\circ}$ ($\theta<35^{\circ}$), the CNLS and Euler growth rates agree well at weak steepness, while the difference increases with steepness. All three approaches nevertheless show a strong attenuation of the growth rate as $\theta_w$ approaches $55^{\circ}$ ($\theta\approx35^{\circ}$). The CNLS model predicts complete restabilization for $22^{\circ}<\theta_w<55^{\circ}$ ($35^{\circ}<\theta<68^{\circ}$), whereas the Euler and Zakharov calculations retain non-zero growth rates; in this interval the CNLS model therefore significantly underestimates class-Ia instability. The upper critical angle, $\theta_w\approx55^{\circ}$, corresponds to $\alpha=0$, while the lower one, $\theta_w\approx22^{\circ}$, corresponds to the vanishing of the effective nonlinear coefficient $\xi+\zeta$ for $A=B$. For $\theta_w<22^{\circ}$ the discrepancies become large again as self- and cross-interaction contributions nearly cancel. These critical regimes lie precisely where the leading-order balance between dispersion and nonlinearity underlying the CNLS approximation becomes fragile.}
\\
\rouge{Overall, the results support the use of the CNLS equations as an efficient reduced model for (i) class-Ib instability at weak steepness over the range of angles considered and (ii) class-Ia instability when $\theta_w>55^{\circ}$ ($\theta<35^{\circ}$), again with accuracy deteriorating as steepness increases.}\\
We also emphasize the importance of fully nonlinear Euler-based computations for validating and extending these predictions into regimes of higher nonlinearity. 
\\
In light of the comparison shown in Fig.~\ref{fig:comp_IK_Badulin_CNLS} and because the CNLS predictions and full-Euler results remain closely aligned at weak steepness, in the following section we will focus our study on SCW with a moderate steepness, $\epsilon = 0.10$. This choice is well justified physically, as in typical ocean conditions the significant wave steepness estimated from measurements of duration 20 minutes is generally quite modest, often on the order of a few percent \citep{Guedes2003,Trulsen2006}.  Thus, studying $\epsilon = 0.10$ represents a weak but physically relevant nonlinearity that captures potentially important instability dynamics without being restrictive. 
\section{Numerical method and set-up}\label{sec3b}
\rouge{To illustrate the formation of extreme waves through modulational instability in crossing seas, we perform numerical simulations of the nonlinear evolution of the most unstable class-Ia and class-Ib perturbations.}
\\
\rouge{We first summarize the numerical method used for the spatial and temporal discretization of the CNLS equations.}
\\
Periodic boundary conditions are imposed in both horizontal directions, and the spatial discretization is performed using a pseudospectral Fourier method. More precisely, Fourier multipliers are applied in spectral space, whereas nonlinear products are evaluated in physical space on a uniformly spaced grid of $(N_x \times N_y)$ points.
\\
For all the simulations presented in this study, we set $(N_x=N_y=128)$ and checked that the results are the same when this resolution is doubled. The computational-domain lengths are defined as
\[
L_x=\frac{2\pi}{p_{\max}}, \qquad L_y=\frac{2\pi}{q_{\max}},
\]
where $(p_{\max},q_{\max})$ denotes the wavevector of the most unstable mode. For $q_{\max}=0$, class Ia, we take $L_y=L_x$.
\\
\rouge{Time integration of the CNLS system is carried out in spectral space using a time-splitting scheme. Numerical accuracy is assessed by monitoring the two wave-action invariants}
\[
\rouge{\mathcal{N}_A=\iint |A|^2\,dx\,dy,\qquad
\mathcal{N}_B=\iint |B|^2\,dx\,dy,}
\]
 \rouge{The relative drifts of these invariants remain negligible over the time intervals reported, and doubling the spatial resolution does not change the displayed results. We verified that they remain conserved up to nine digits. }
\\
The initial conditions for the CNLS model are chosen as:
$$A(x,y,t=0)=A_0+\epsilon_l\exp(i (p_{max} x+q_{max} y))+\epsilon_l\exp(-i (p_{max} x+q_{max} y)),$$
$$B(x,y,t=0)=B_0+\epsilon_l\exp(i (p_{max} x+q_{max} y))+\epsilon_l\exp(-i (p_{max} x+q_{max} y)).$$
\\
\rouge{For the class-Ib calculation, the same small sideband seed is placed in both envelopes for numerical symmetry, but the selected wavevector lies on the resonant $A$ branch. The corresponding $B$ sidebands are non-resonant and remain much smaller during the first focusing--recurrence cycle.}
\\
The surface elevation is computed at each time using the equation (\ref{eq:eta}).
\\
%
As a second validation, we verified that the numerical simulations accurately reproduce the theoretical growth rate of the most unstable mode during the linear stage, before nonlinear saturation.

\begin{figure}
		\centering
		a)\includegraphics[width=0.44\textwidth]{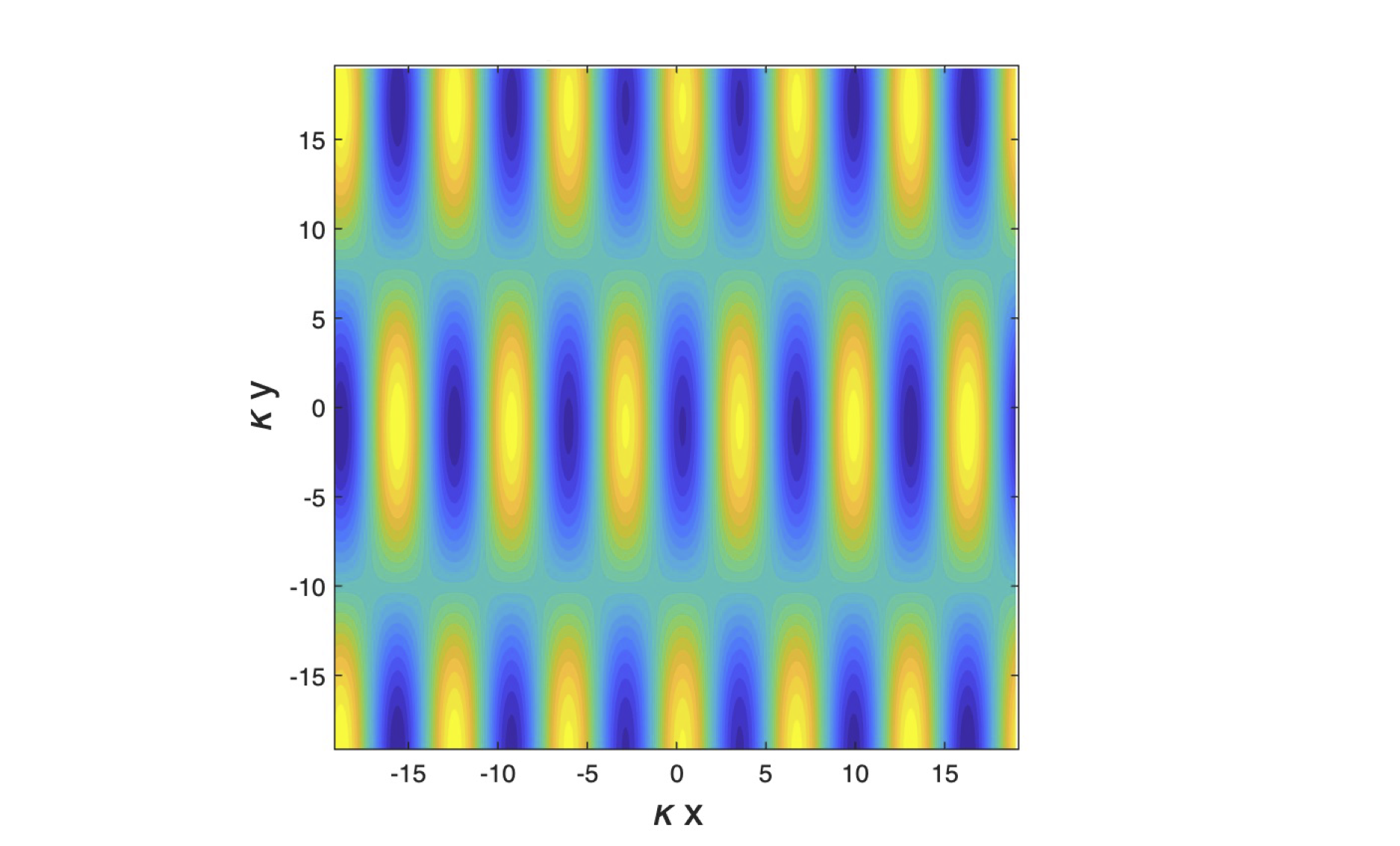}
		b)\includegraphics[width=0.44\textwidth]{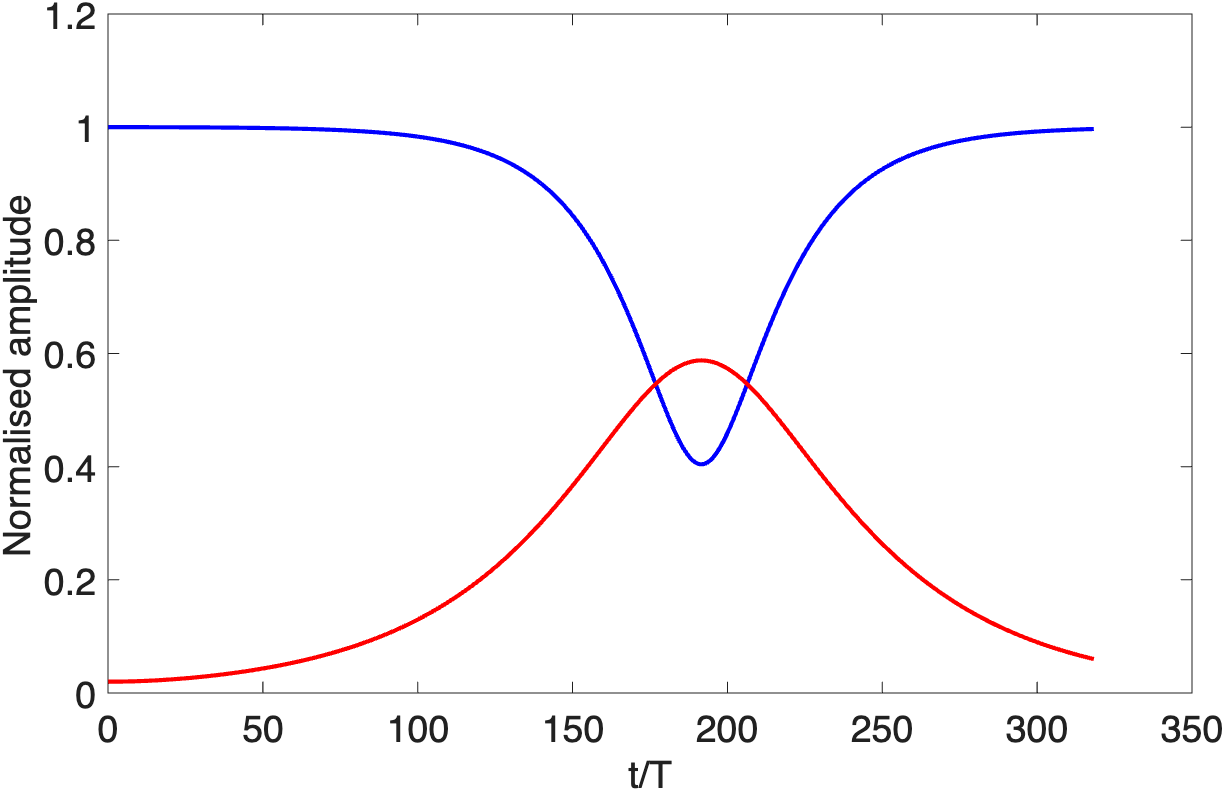}
		c)\includegraphics[width=0.44\textwidth]{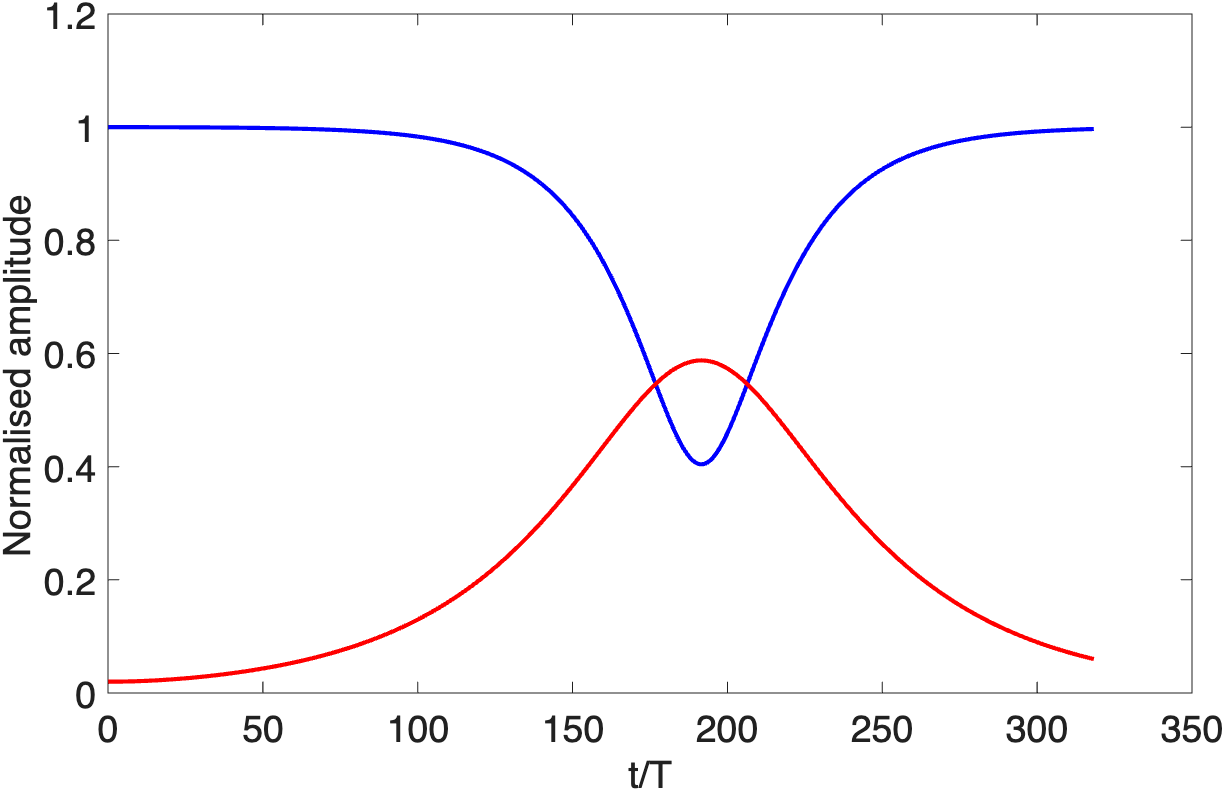}
		\caption{Numerical simulation of the nonlinear evolution of class Ia instability. (a) Initial condition of the surface elevation $\eta$: the SCW with $\theta_w=80^\circ$ ($\theta=10^\circ$) and $\epsilon=0.1$, disturbed by the most unstable linear perturbation of amplitude $\epsilon_l=10^{-3}$. (b,c) Fermi–Pasta–Ulam recurrence for modulated wave groups of envelope amplitudes A and B, respectively. The carrier-wave amplitude is shown in blue, while the satellite amplitudes are shown in red. The two satellite amplitudes are indistinguishable. Time is normalized using the carrier wave period $T$.
}
\label{fig:in_rec_Ia}
\end{figure}
\begin{figure}
		\centering
		a)\includegraphics[width=0.44\textwidth]{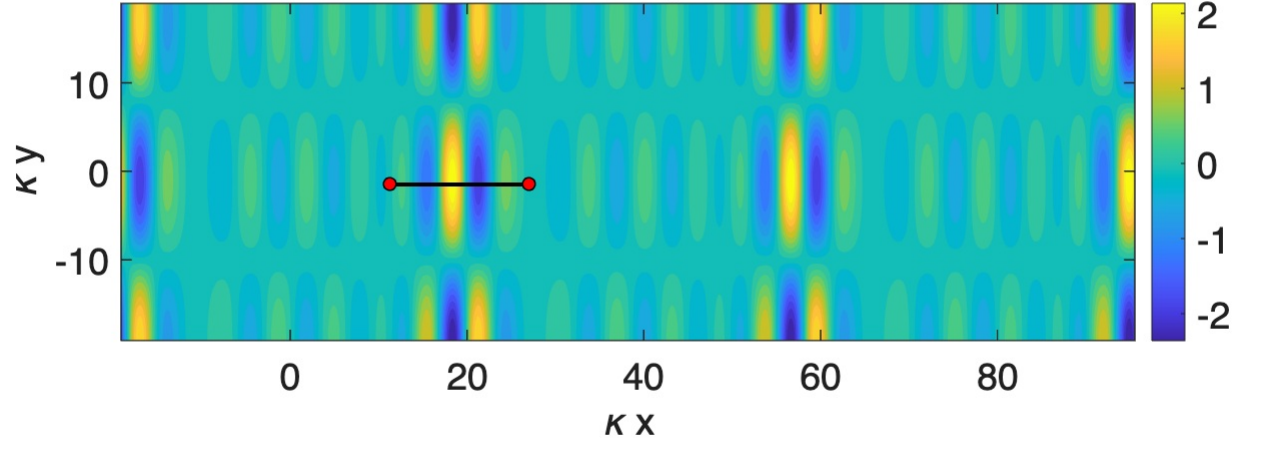}
		b)\includegraphics[width=0.44\textwidth]{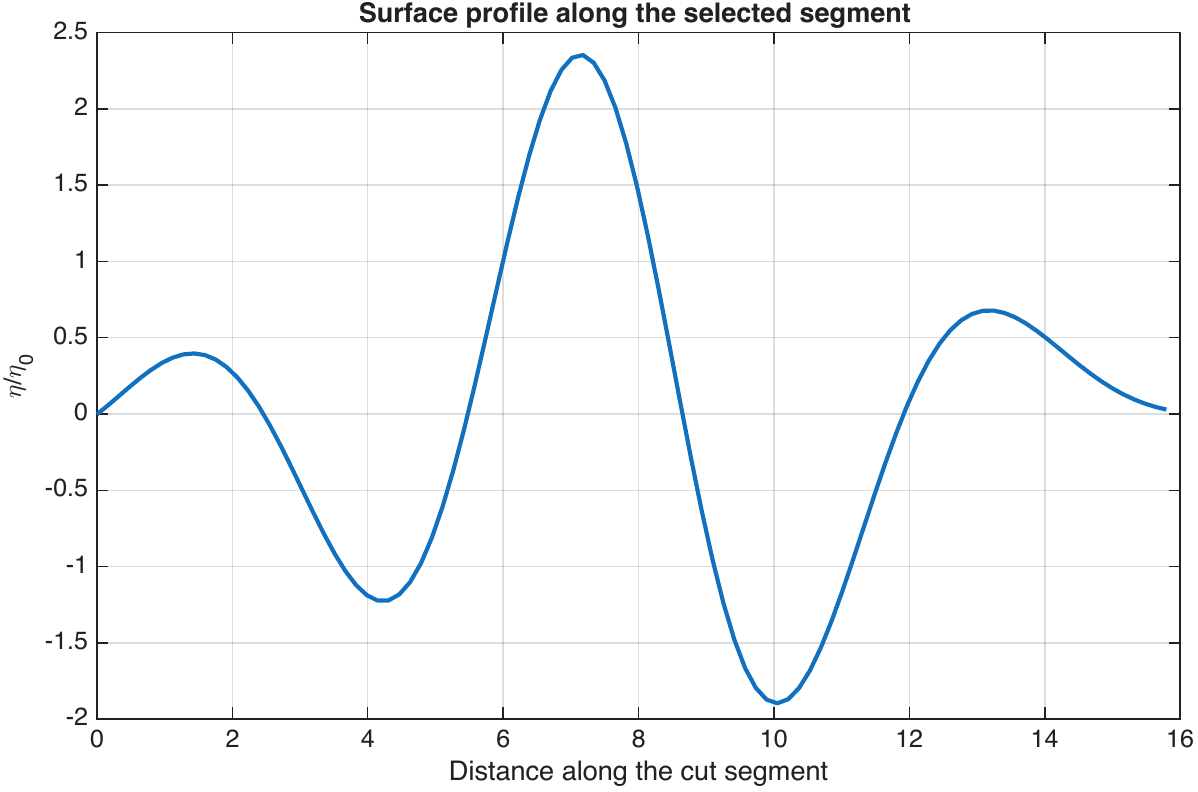}
		c)\includegraphics[width=0.7\textwidth]{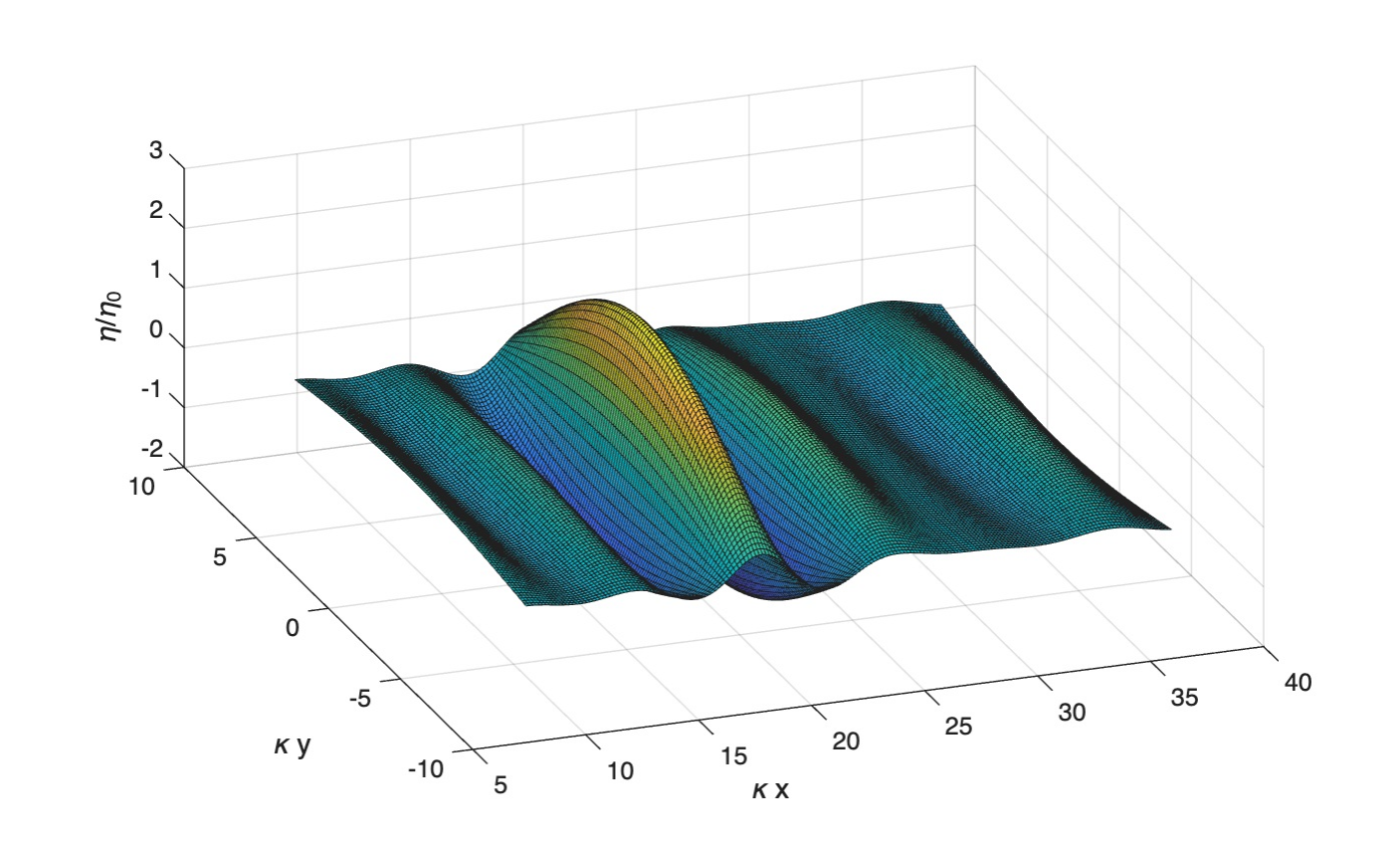}
		\caption{\rouge{Numerical simulation of the nonlinear evolution of class Ia instability. (a) Free-surface elevation at the time of maximum modulation. (b) Free-surface profile along the line indicated in panel (a), showing a strongly localized extreme elevation in this realization. (c) Three-dimensional view of the same event. The detailed crest/trough pattern and the number of neighbouring oscillations depend on phase and steepness.}
}
\label{fig:rogue_Ia}
	\end{figure}

\begin{figure}[h!]
		\centering
		a)\includegraphics[width=0.3\textwidth]{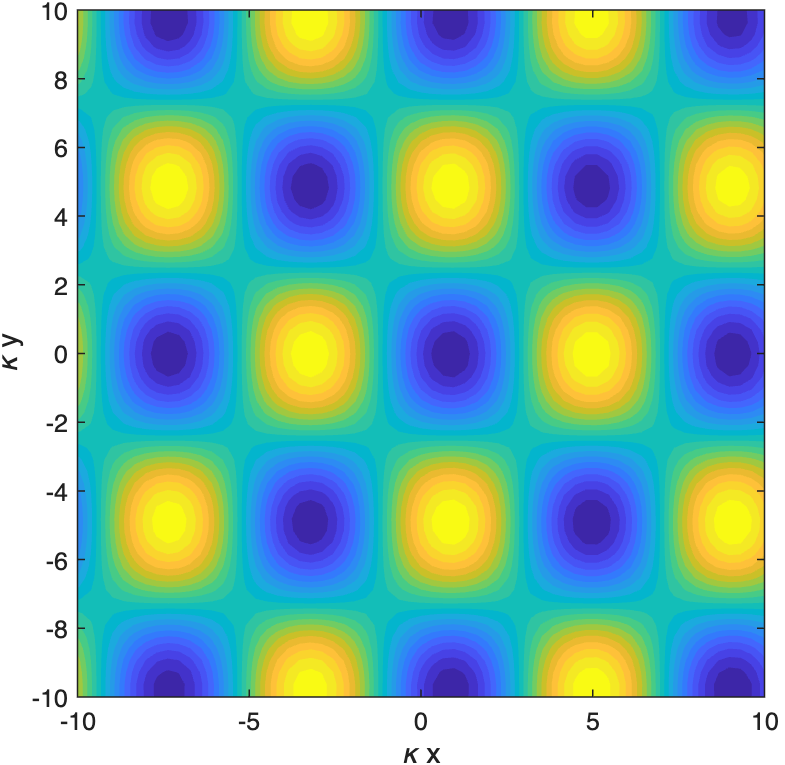}
		b)\includegraphics[width=0.47\textwidth]{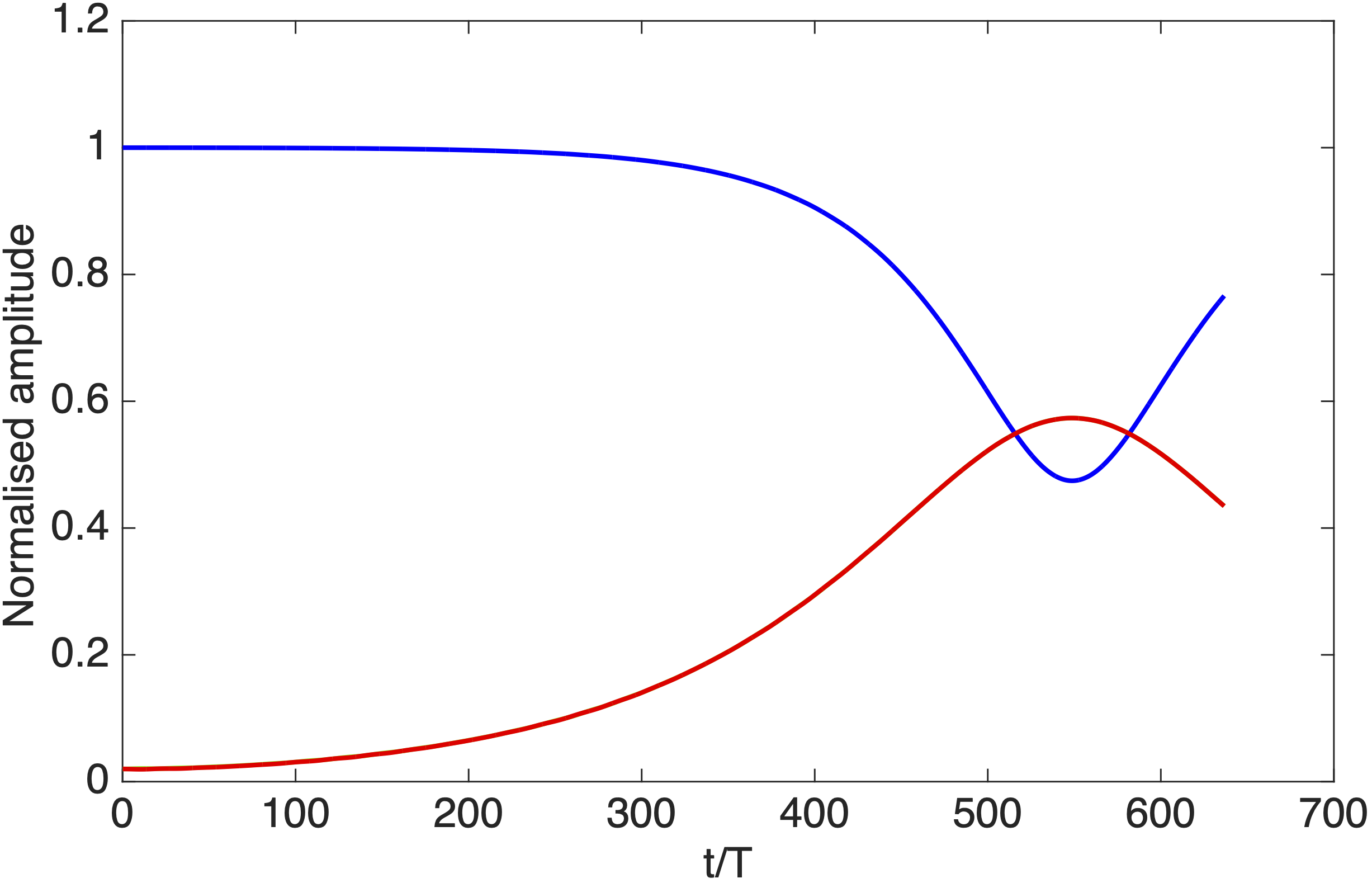}
		c)\includegraphics[width=0.47\textwidth]{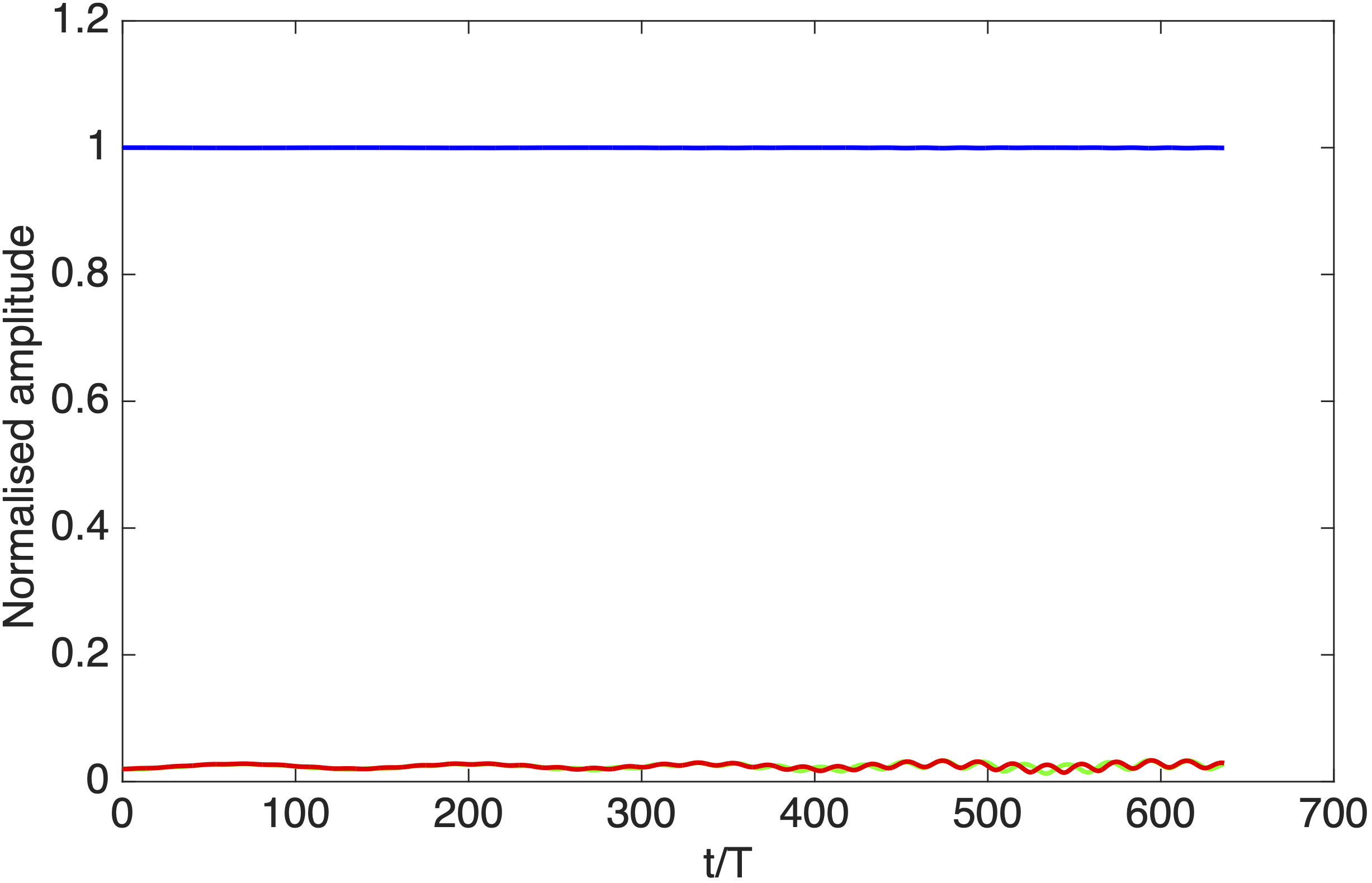}
		\caption{\rouge{Numerical simulation of the nonlinear evolution of class Ib instability. (a) Initial condition of the surface elevation $\eta$: the SCW with $\theta_w=50^\circ$ ($\theta=40^\circ$) and $\epsilon=0.15$, superimposed with the most unstable linear perturbation of amplitude $\epsilon_l=10^{-2}$. (b,c) Fermi--Pasta--Ulam recurrence for the modulated wave groups of envelope amplitudes $A$ and $B$, respectively. Carrier amplitudes are shown in blue and satellite amplitudes in red and green. The $A$ branch undergoes strong recurrent modulation, whereas the $B$ branch remains nearly unchanged over the displayed time window; small non-resonant disturbances may develop at longer times. Time is normalized by the carrier period $T$.}}
  \label{fig:in_rec_Ib}
\end{figure}
	\begin{figure}[h!]
		\centering
		a)\includegraphics[width=0.44\textwidth]{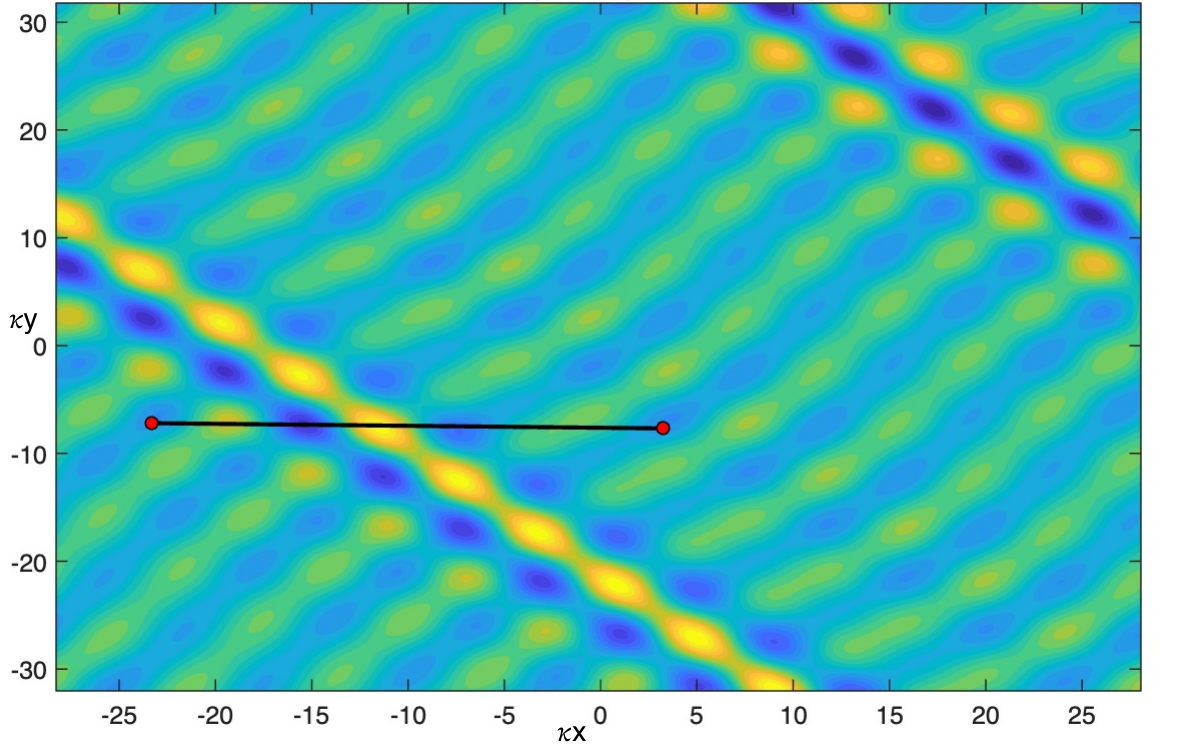}
		b)\includegraphics[width=0.44\textwidth]{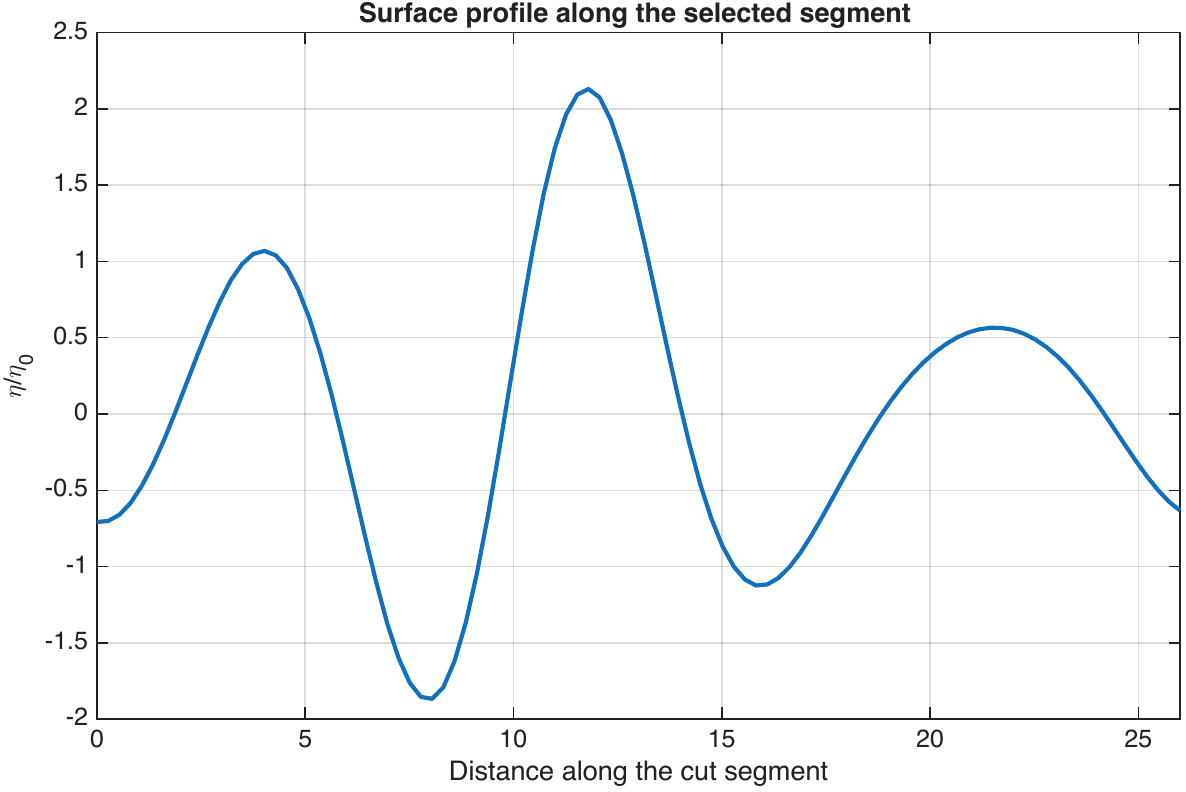}
		c)\includegraphics[width=0.7\textwidth]{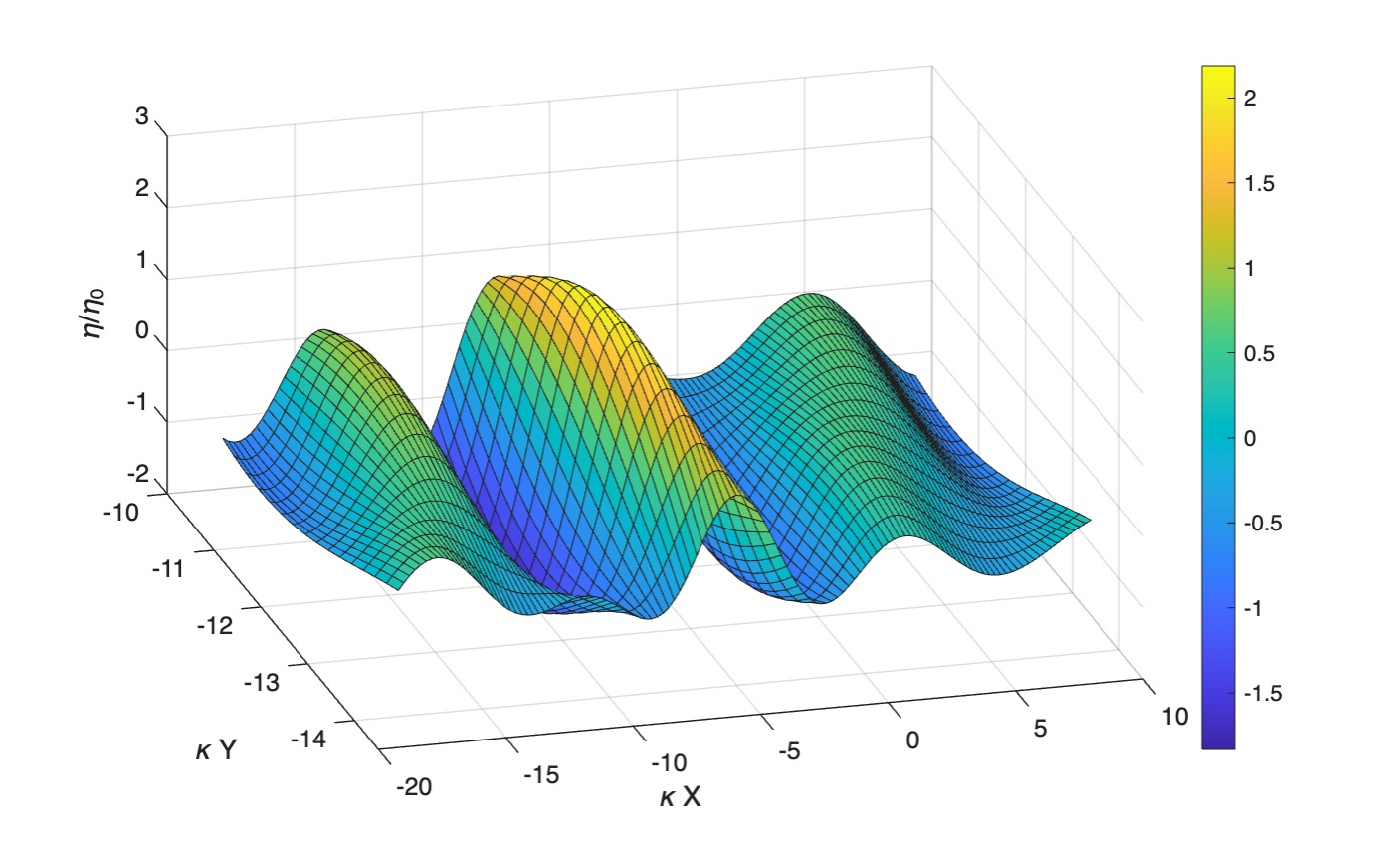}
		\caption{\rouge{Numerical simulation of the nonlinear evolution of class Ib instability. (a) Free-surface elevation at the time of maximum modulation. (b) Free-surface profile along the line indicated in panel (a), showing a strongly localized extreme elevation in this realization. (c) Three-dimensional view of the same event.}}
  \label{fig:rogue_Ib}
	\end{figure}

\rouge{The nonlinear simulations reveal two distinct mechanisms of modulational energy transfer. For class Ia, the initially unstable perturbation shown in Fig.~\ref{fig:in_rec_Ia}(a) extracts energy from both carrier modes. As illustrated in Fig.~\ref{fig:in_rec_Ia}(b,c), the two carrier amplitudes decrease simultaneously while symmetric satellite modes grow and subsequently return energy to the carriers, producing a clear Fermi--Pasta--Ulam recurrence. At maximum modulation, the amplified sidebands generate strong spatial localisation of the free surface, Fig.~\ref{fig:rogue_Ia}. The line profile shown is one realization of this localized event.
A qualitatively different behavior occurs for class Ib. The class-Ib wavevector is resonant with the $A$ branch, whose carrier and satellites undergo a recurrent energy exchange, while the corresponding $B$ sidebands remain small over the first focusing--recurrence cycle, Fig.~\ref{fig:in_rec_Ib}(b,c). At longer times small disturbances of $B$ become visible. The class-Ib evolution also produces a strongly localized extreme free-surface event, Fig.~\ref{fig:rogue_Ib}, but the detailed crest/trough pattern is phase- and steepness-dependent.}
\rouge{
	At maximum modulation, both instability mechanisms lead to a strong
	spatial localisation of the free-surface elevation. The instantaneous
	crest--trough pattern shown in Figs.~\ref{fig:rogue_Ia} and
	\ref{fig:rogue_Ib} should not, however, be interpreted as a universal
	geometrical signature of either instability class. Indeed, the detailed
	surface profile depends on the instantaneous amplitudes and relative
	phases of the Fourier components and may therefore change with the wave
	steepness and with the stage of the modulation cycle.
}

\rouge{
	It is useful to quantify the corresponding free-surface amplification.
	We define
	\begin{equation}
		G_\eta =
		\frac{
			\displaystyle \max_{x,y}|\eta(x,y,t_{\max})|
		}{
			\displaystyle \max_{x,y}|\eta(x,y,0)|
		},
		\label{eq:eta_amplification}
	\end{equation}
	where $t_{\max}$ denotes the time at which the modulation reaches its
	maximum. The use of $|\eta|$ makes this definition independent of whether
	the largest free-surface excursion is a crest or a trough. For the
	simulations presented here, we obtain approximately
	\[
	G_\eta^{\mathrm{Ia}}\simeq 2.3,
	\qquad
	G_\eta^{\mathrm{Ib}}\simeq 2.1.
	\]
	Hence, in the two examples considered here, the class-Ia instability
	produces a slightly larger maximum free-surface amplification than the
	class-Ib instability.
}

\rouge{
	These amplification factors concern the physical free-surface elevation
	$\eta$ and must be distinguished from amplification factors associated
	with the envelope of the scalar NLS equation. In particular, for the
	class-Ib solution discussed in Section~3.2, the scalar NLS equation governs
	the envelope $A$, whereas the free surface is reconstructed, to leading
	order, as
	\[
	\eta \simeq
	\Re\left(Ae^{i\theta_A}+Be^{i\theta_B}\right).
	\]
	The maximum value of $\eta$ therefore depends on the contribution of both
	crossing waves and on their relative phases, and no universal scalar-NLS
	amplification factor can be directly assigned to the free-surface
	elevation.
}

\rouge{
	Finally, since the two numerical examples correspond to different
	crossing angles and different initial wave steepnesses, the above values
	should only be regarded as a comparison between the particular cases
	shown in Figs.~\ref{fig:rogue_Ia} and \ref{fig:rogue_Ib}, and not as a
	general ordering of the amplification produced by class-Ia and class-Ib
	instabilities.
}
\rouge{This quantity is not the same as the envelope-amplification factor of the integrable scalar 1+1D NLS equation, because here the physical surface elevation is reconstructed from two crossing envelopes and, for class Ia, both envelopes participate in the resonance.}

\rouge{For class Ia, \cite{liu2022} introduced a crossing-sea Benjamin--Feir index (CBFI), which compares nonlinear and dispersive effects:}
\[
\rouge{CBFI=\frac{\epsilon}{\delta k}\sqrt{\left|\frac{\xi+\zeta}{\alpha}\right|},}
\]
\rouge{where $\delta k$ is a typical dimensionless spectral bandwidth. For the class-Ib scalar reduction, a natural deterministic Benjamin--Feir index is the ratio of the characteristic nonlinear modulation wavenumber to the spectral bandwidth,}
\[
\rouge{BFI_{\mathrm{Ib}}=\frac{A_0}{\delta k_{\parallel}}
\sqrt{\left|\frac{\xi}{\alpha_{\parallel}}\right|},\qquad
\alpha_{\parallel}=-\frac18,\quad \xi=-\frac12,}
\]
\rouge{so that $BFI_{\mathrm{Ib}}=2A_0/\delta k_{\parallel}=\epsilon/\delta k_{\parallel}$ because $\epsilon=2A_0$ in the present notation. Here $\delta k_{\parallel}$ denotes the spectral bandwidth measured along the incident-wave direction. As usual for the BFI, numerical prefactors depend on the precise convention used to define spectral bandwidth and steepness.}

\section{Conclusion}

In this work, the modulational instability of short-crested waves in deep water has been investigated within the framework of a system of coupled nonlinear Schr{\"o}dinger equations. Particular attention has been devoted to interpreting the unstable modes according to the class Ia and class Ib classification previously introduced for the exact stability problem of fully nonlinear short-crested waves. This classification provides a useful physical distinction between two different resonant mechanisms. Class Ia involves a coupled quartet interaction containing the two fundamental components of the short-crested-wave field, whereas class Ib consists of two separate degenerate quartet interactions, each associated with one of the incident plane waves.
\\
The linear stability analysis has shown that the geometry and intensity of the unstable regions strongly depend on the crossing angle. For near-long-crested configurations, class Ia instability is dominant, and its most amplified modulation propagates along the direction in which the group-velocity projections of the two incident wave trains coincide. At intermediate crossing angles, class Ib becomes dominant, and the most unstable modulation propagates along the direction of one of the incident wave trains. \rouge{Moreover, the resonant core of the dominant class-Ib instability is described by the classical scalar 1+1D nonlinear Schr\"odinger mechanism when the non-resonant response of the second envelope is an exact reduction of the full CNLS dynamics for a non-zero second carrier with constant amplitude and variable phase.}
\\
The maximal growth rates predicted by the CNLS system have been compared with results obtained from the fully nonlinear Euler equations and from the Zakharov equation. \rouge{In the weakly nonlinear regime, the three approaches are generally in good agreement away from the class-Ia critical-angle region. For class Ib, the CNLS predictions agree well with the Euler and Zakharov values at weak steepness over the angular range considered, while quantitative discrepancies become appreciable as the steepness increases.} For class Ia instabilities, good agreement is obtained for $\theta_w>55^\circ$, particularly at small and moderate steepness. Conversely, significant discrepancies arise for smaller values of $\theta_w$, especially close to the critical angles at which either the dispersive coefficient $\alpha$ or the effective nonlinear coefficient $\xi+\zeta$ vanishes. In these regimes, the balance between dispersion and nonlinearity underlying the CNLS approximation is weakened, and higher-order nonlinear and dispersive effects can no longer be neglected.
\\
\rouge{Direct numerical simulations of the CNLS equations have also been performed to investigate the nonlinear development of the two instability classes. For class Ia, the unstable perturbation extracts energy simultaneously from the carriers of both fundamental crossing-wave modes. The recurrent exchange of energy between the carriers and their satellites leads to a symmetric Fermi--Pasta--Ulam recurrence and, at maximum modulation, to a strongly localized free-surface extremum. For class Ib, only the branch resonant with the selected incident-wave direction exhibits strong modulational growth during the first cycle, whereas the second branch remains nearly unchanged and shows only a weak non-resonant response. The resulting energy transfer is therefore asymmetric.} \rouge{Despite these distinct modal mechanisms, both instability classes are capable of generating strongly localized free-surface extremes. For the two examples shown here, the normalized free-surface extremum is larger in the class-Ia simulation.}
\\
These results demonstrate that the CNLS system constitutes an efficient reduced model for identifying the dominant modulational-instability mechanisms of short-crested waves and for describing their early nonlinear development. In particular, it captures the two classes of resonant interactions between fundamental modes and satellites, their recurrent spectral energy exchanges, and the formation of spatially \rouge{localized} extreme waves. Nevertheless, its quantitative validity remains restricted by the assumptions of weak nonlinearity and narrow spectral bandwidth. Extensions based on higher-order equations, the Zakharov formulation, or fully nonlinear Euler simulations are therefore required to investigate larger steepnesses, broader spectra, permanent spectral downshifting, wave breaking, and the long-time evolution of the resulting extreme events. Such extensions would also allow the robustness of the present deterministic mechanisms to be assessed in realistic random crossing-sea states.

\bigskip

{\bf Funding.} This research received funding from the Centre National d’Études Spatiales (CNES), under grant
CNES OTP 60115, 2023-2026, for the project {\bf CROSSEAS}.


\bibliography{sn-bibliography}

\end{document}